\documentclass{article}
\usepackage{arxiv}
\usepackage[utf8]{inputenc}
\usepackage[T1]{fontenc}
\usepackage{amsmath,amsfonts,bm}
\usepackage{graphicx}
\usepackage{natbib}
\usepackage{booktabs}
\usepackage{longtable}
\usepackage[font=small,labelfont=bf]{caption}
\usepackage[colorlinks=true,allcolors=blue]{hyperref}
\usepackage{url}
\usepackage{doi}
\usepackage{authblk}
\bibpunct{(}{)}{;}{a}{}{,}

\newcommand{\nCMIP}{37}

\title{ENSO Simulation in a Coupled AI Climate Emulator}
\author[1]{Gerardo Rivera Tello\thanks{Corresponding authors: Gerardo Rivera Tello (\texttt{griverat@hawaii.edu}) and Christina Karamperidou (\texttt{ckaramp@hawaii.edu})}}
\author[1]{Jake W. Casselman}
\author[1]{Christina Karamperidou}
\affil[1]{Department of Atmospheric Sciences, School of Ocean and Earth Science and Technology, University of Hawai’i at Mānoa, Honolulu, HI, USA}
\date{}
\renewcommand{\shorttitle}{ENSO Simulation in a Coupled AI Climate Emulator}
\renewcommand{\headeright}{Preprint}
\renewcommand{\undertitle}{\mbox{}\vspace{-\baselineskip}}
\fancypagestyle{firstpage}{\fancyhf{}\chead{\footnotesize\itshape This Work has been submitted to Journal of Climate. Copyright in this Work may be transferred without further notice.}\cfoot{\thepage}}

\begin{document}
\maketitle
\thispagestyle{firstpage}

\begin{abstract}
\noindent Coupled climate emulators based on artificial intelligence simulate centuries of climate at a fraction of the cost of their training models. Their evaluation has focused on El Niño-Southern Oscillation (ENSO) statistics, and whether they reproduce the processes that generate it remains largely untested. We evaluate ENSO in five 500-yr control simulations of SamudrACE against its training model GFDL-CM4, reanalyses, and 37 CMIP6 models. We examine its feedbacks, recharge oscillator dynamics, and heat budget together with its statistics and teleconnections. SamudrACE largely inherits the tropical Pacific mean state, the ENSO feedbacks, and the recharge oscillator period of GFDL-CM4. It also retains the frequency of eastern Pacific and coastal El Niño events and the relationship between ENSO amplitude and the zonal sea surface temperature gradient. Its main departure is a weaker stochastic forcing, consistent with its lower ENSO amplitude and the near absence of very strong events. This weaker ENSO is more regular, with most of its variability near 3 years and El Niño events that tend to recur at that interval, consistent with locking to a subharmonic of the annual cycle. Such a regular oscillation affects predictability, with a decrease in the autocorrelation of Niño-3.4 anomalies across boreal spring about twice as large as in its training model. With weaker warm anomalies in the eastern Pacific, the tropical rainfall response is displaced westward, while boreal winter teleconnections are otherwise retained. These results suggest that although coupled emulators can reproduce ENSO statistics, some of the processes that generate it may need improvement.
\end{abstract}

\section*{Significance Statement}
Artificial intelligence emulators can simulate centuries of climate at a small fraction of the cost of the climate models they are trained on, but it is unclear whether they reproduce El Niño for the right reasons. We examine El Niño and La Niña in long simulations of one such emulator and compare them with its training model, with observations, and with other climate models. The emulator largely reproduces the ocean and atmosphere interactions that produce these events, but its events are weaker and recur too regularly, and very strong El Niño events are almost absent. These results indicate where caution is needed when using the emulator and suggest that it lacks part of the weather variability that triggers El Niño.

\section{Introduction}

The El Niño-Southern Oscillation (ENSO) is the strongest source of interannual climate variability on Earth, arising from coupled interactions between the ocean and the atmosphere in the tropical Pacific and reaching remote regions through atmospheric teleconnections \citep{ropelewski_1987,trenberth_1998,mcphaden_2006,timmermann_2018,taschetto_2020}. Its warm phase grows through the Bjerknes feedback, in which weaker trade winds reduce upwelling and warm the eastern equatorial Pacific, further weakening the winds \citep{bjerknes_1969}, while the discharge of equatorial heat content terminates events and favors the opposite phase \citep{wyrtki_1985,jin_1997,meinen_2000}. ENSO events also differ widely from one another \citep{capotondi_2015,timmermann_2018,capotondi_2020}. The extreme El Niño events of 1982/83 and 1997/98 brought deep convection into the normally dry eastern equatorial Pacific \citep{cai_2014,takahashi_2016}, whereas other events peak in the central Pacific with a distinct structure and distinct teleconnections \citep{ashok_2007,kao_2009,kug_2009,mckenna_2023,menzo_2025}. La Niña events tend to be weaker than El Niño events \citep{burgers_1999,an_2004,okumura_2010} but often persist for two years or longer \citep{okumura_2010,dinezio_2014}, an asymmetry that, together with El Niño diversity, reflects the nonlinear character of the coupled dynamics \citep{takahashi_2011,dommenget_2013,karamperidou_2017}.

Reproducing this behavior requires a model to capture the coupled feedbacks and their nonlinearities, and coupled general circulation models (GCMs) still struggle to do so after several generations of development \citep{guilyardi_2009,bellenger_2014,guilyardi_2020}. Most GCMs simulate an equatorial cold tongue that is too cold and extends too far west, often together with a double intertropical convergence zone \citep{li_2014}, and underestimate both the Bjerknes feedback and the heat flux damping, so that a realistic ENSO amplitude can arise from compensating errors \citep{kim_2011a,bellenger_2014,bayr_2019}. The same biases shape ENSO diversity. Changes in the tropical Pacific mean state alter how often eastern Pacific (EP), central Pacific (CP), and coastal El Niño events occur \citep{karamperidou_2022, riveratello_2026}. ENSO amplitude also varies with the zonal sea surface temperature (SST) gradient on decadal to centennial time scales, although the sign of this relationship changes over time \citep{wyman_2020}. Some types of events occur only a few times per century, and ENSO itself changes in amplitude and character from one century to the next without any change in forcing. A few decades of observations or model output therefore give only a limited sample, and centuries of simulation are needed to characterize ENSO in a model \citep{wittenberg_2009,stevenson_2010,wittenberg_2014}.

Because simulations of this length are computationally expensive with GCMs, they are rarely repeated as ensembles. This cost has motivated the development of emulators based on artificial intelligence (AI) that aim to reproduce the behavior of the GCMs they are trained on. The first applications of AI to ENSO focused on improving its prediction \citep{ham_2019,petersik_2020,ham_2021,riveratello_2023a,zhou_2023}. Advances in model architectures later made it possible to generate complete and physically consistent global fields, and machine learning weather models matched or exceeded the skill of operational numerical weather prediction at medium range \citep{bi_2023,lam_2023}. The same methods are now being extended to subseasonal and seasonal time scales, where ENSO is the main source of predictability \citep{wang_2024}. These developments made such emulators possible, and current climate emulators remain stable for decades to centuries at a small fraction of the cost of the GCMs they emulate \citep{watt-meyer_2023,watt-meyer_2025,dheeshjith_2025}. Atmospheric emulators forced with SST reproduce the atmospheric response to El Niño \citep{watt-meyer_2025,chen_2026}, but in such uncoupled configurations ENSO is imposed through the prescribed boundary conditions, and generating it requires coupling the atmosphere and the ocean \citep{wang_2024,duncan_2026}. SamudrACE, which joins the atmospheric emulator ACE2 with the ocean emulator Samudra, is noteworthy as it remains stable for centuries and develops realistic ENSO \citep{duncan_2026}.

Other coupled emulators have had more difficulty at this task. Their variability tends to be too weak when the ocean component lacks subsurface dynamics \citep{hua_2026} or when the atmospheric feedbacks in the tropical Pacific are too weak \citep{antonio_2026}, and part of the ENSO power spectrum can be lost when the atmosphere is deterministic \citep{wu_2026}. Capturing ENSO thus requires an emulator to represent the memory of the subsurface ocean, the atmospheric feedbacks, and the stochastic forcing that sustain it. The atmospheric response to ENSO poses a further challenge, as emulated teleconnections can be too strong or fail to capture the nonlinear response, even when SST is prescribed \citep{hua_2026,chen_2026}. Because SamudrACE learns the coupled system solely from GFDL-CM4 output, its ability to reproduce ENSO processes, predictability, and mean state dependence reveals what it has learned and where the information is lost. SamudrACE produces a realistic ENSO but one that still departs from GFDL-CM4, with weaker and more regular variability concentrated at periods of 2-4 years \citep{duncan_2026,banerjee_2026}. These departures were identified from the amplitude, spectrum, and asymmetry of ENSO. Previous work found realistic atmospheric feedbacks in the emulator \citep{antonio_2026}, but whether it reproduces the feedbacks, recharge dynamics, and nonlinearities of ENSO in GFDL-CM4 has not been examined. As in GCMs, compensating errors could give an emulator a realistic ENSO for the wrong reasons \citep{bayr_2019}, and evaluations of Earth system models based on machine learning increasingly call for process-based assessments of this kind \citep{ullrich_2025,hua_2026}.

In this study, we evaluate ENSO in control simulations of SamudrACE against GFDL-CM4, ocean and atmospheric reanalyses, and \nCMIP{} preindustrial control simulations from the Coupled Model Intercomparison Project phase 6 (CMIP6), using diagnostics of the processes that drive ENSO, its predictability, and its relationship with the mean state alongside those of its statistics and teleconnections. The comparison with GFDL-CM4 identifies what the emulator inherits from its training model, and the CMIP6 ensemble places its departures within the range of GCMs, allowing us to identify potential areas of improvement toward the use of coupled emulators for ENSO prediction. Section \ref{sec:methods} describes the simulations, data, and diagnostics, section \ref{sec:results} presents the results, and section \ref{sec:discussion} discusses their implications for coupled AI climate emulators.

\section{Data and Methods}\label{sec:methods}

\subsection{Simulations and reference data}

SamudrACE \citep{duncan_2026} is a coupled AI climate emulator that combines the ACE2 atmospheric emulator with the Samudra ocean emulator \citep{dheeshjith_2025}, both trained on output from the GFDL-CM4 coupled model. The two components share a 1$^\circ$ horizontal grid, with 8 vertical levels and output every 6 hours in the atmosphere and 19 vertical levels and output every 5 days in the ocean. We use the pretrained SamudrACE-CM4-piControl checkpoint, whose architecture and training are described by \citet{duncan_2026}.

We ran five control simulations of 500 years with fixed preindustrial forcing, initialized from GFDL-CM4 piControl states 2 yr apart (nominal years 0311, 0313, 0315, 0317, and 0319). All five simulations are compared with years 0151-0650 of the GFDL-CM4 piControl simulation \citep{held_2019}.

Ocean fields are taken from the Ocean Reanalysis System 5 \citep[ORAS5;][]{zuo_2019} and atmospheric fields from the fifth generation of the European Centre for Medium-Range Weather Forecasts atmospheric reanalysis \citep[ERA5;][]{hersbach_2020}; hereafter referred to as the reanalysis. We use monthly SST, sea surface height, potential temperature, and currents from ORAS5; and monthly precipitation, geopotential height at 500 hPa (Z500), winds at 150, 200, and 250 hPa, zonal wind stress, and net surface heat flux from ERA5. We use a common period for these datasets that covers 1979-2025.

We also analyze the piControl simulations of the CMIP6 models \citep{eyring_2016}, with GFDL-CM4 excluded for a direct comparison with the AI emulator. We use one member per model and retain the \nCMIP{} models that provide all the variables used here (Table S1), namely SST, sea surface height, ocean potential temperature and currents, zonal wind stress, surface radiative and turbulent heat fluxes, precipitation, Z500, and winds at 150-250 hPa. All diagnostics use the last 200 yr of each simulation, the length of the shortest record among these models.

\subsection{Mean state and ENSO statistics}

The mean state of the tropical Pacific is described by the time means of SST, zonal wind stress, precipitation, and the depth of the 20$^\circ$C isotherm, interpolated to a 2$^\circ$ grid over 16$^\circ$S-16$^\circ$N, 118$^\circ$E-68$^\circ$W. SST, wind stress, and isotherm depth are averaged over 2$^\circ$S-2$^\circ$N, and precipitation over 150$^\circ$-100$^\circ$W.

The Oceanic Niño index (ONI) is the running mean over 3 months of the SST anomaly averaged over the Niño-3.4 region (5$^\circ$S-5$^\circ$N, 170$^\circ$-120$^\circ$W). The relative ONI \citep[RONI;][]{lheureux_2024} is computed in the same way after subtracting the SST anomaly averaged over the tropics (20$^\circ$S-20$^\circ$N) and is rescaled for each calendar month to account for the reduction in variance. Following the NOAA Climate Prediction Center (CPC), El Niño (La Niña) events are periods of at least five consecutive overlapping seasons of 3 months with the ONI at or above 0.5$^\circ$C (at or below $-0.5^\circ$C). Events are classified by the magnitude of their peak ONI with the thresholds commonly used by the CPC, as weak (0.5$^\circ$-1.0$^\circ$C), moderate (1.0$^\circ$-1.5$^\circ$C), strong (1.5$^\circ$-2.0$^\circ$C), or very strong ($\geq$2.0$^\circ$C). We use RONI in the main text and provide the equivalent figures with ONI in the supplemental material.

ENSO characteristics and processes are evaluated with the CLIVAR 2020 ENSO Metrics Package \citep{planton_2021}. The characteristics are the amplitude, seasonality, asymmetry, and duration of the Niño-3.4 SST anomaly and the diversity of the longitude of peak event anomaly, and the process metrics are the Bjerknes feedback, the heat flux damping, the SST change driven by the ocean, the thermocline feedback, and the response of sea surface height to the wind. We further characterize the Niño-3.4 SST anomaly by its variance-preserving power spectrum, estimated with Welch's method over segments of 100 years, its Morlet wavelet power, tested against a red noise background at the 95\% level \citep{torrence_1998}, its standard deviation for each calendar month, its autocorrelation function, and the correlation of the relative Niño-3.4 SST anomaly by start month and lag \citep{webster_1992,torrence_1998b}.

The relationship between ENSO and the mean state is assessed following \citet{wyman_2020}, as the 60-yr moving correlation between the 40-yr moving standard deviation of the December-February (DJF) Niño-3 SST anomaly and the 40-yr moving mean of the zonal SST gradient (dSST) between the western (5$^\circ$S-5$^\circ$N, 100$^\circ$E-180$^\circ$) and eastern (5$^\circ$S-5$^\circ$N, 160$^\circ$-80$^\circ$W) equatorial Pacific. The distribution of these correlations is compared with that of red noise. The reanalysis is too short for this analysis.

ENSO diversity is characterized by the E and C indices of \citet{takahashi_2011}. We compute the two leading empirical orthogonal functions (EOFs) of monthly SST anomalies over 10$^\circ$S-10$^\circ$N, 110$^\circ$E-70$^\circ$W and combine their standardized principal components (PCs), PC1 and PC2, for a 45$^\circ$ rotation as $E = (\mathrm{PC1} - \mathrm{PC2})/\sqrt{2}$ and $C = (\mathrm{PC1} + \mathrm{PC2})/\sqrt{2}$. The skewness of the monthly E and C indices is computed over the full record and over nonoverlapping segments of 50 years. EP (CP) El Niño events are the years whose DJF E (C) index exceeds one standard deviation \citep{mckenna_2023}.

Coastal El Niño events are identified following \citet{riveratello_2026} as February-April (FMA) seasons in which the standardized relative SST anomaly over the Niño-1+2 region (10$^\circ$S-0$^\circ$, 90$^\circ$-80$^\circ$W) and the standardized precipitation anomaly over the same region are both at least 0.8, while the standardized relative Niño-3.4 SST anomaly stays below 0.5. Relative anomalies are computed as for RONI.

ENSO nonlinearity is measured by the parameter $\alpha$ of \citet{karamperidou_2017}, the quadratic coefficient of the least squares fit
\begin{equation}
  \mathrm{PC2} = \alpha\,\mathrm{PC1}^{2} + b\,\mathrm{PC1} + c
  \label{eq:alpha}
\end{equation}
to DJF means of the PC phase space. We compute $\alpha$ for the full record of each dataset and for nonoverlapping segments of 50 years.

\subsection{ENSO dynamics}

The recharge oscillator \citep{jin_1997} represents ENSO as a system of two variables, the SST anomaly $T$ in the eastern equatorial Pacific and the anomaly $h$ of equatorial heat content,
\begin{align}
  \frac{dT}{dt} &= R\,T + F_{1}\,h + \xi_{T}, \\
  \frac{dh}{dt} &= -\varepsilon\,h - F_{2}\,T + \xi_{h},
\end{align}
where $R$ is the Bjerknes growth rate, $F_{1}$ the thermocline feedback on SST, $F_{2}$ the discharge of warm water driven by the winds, $\varepsilon$ the ocean adjustment damping, and $\xi_{T}$ and $\xi_{h}$ the stochastic forcing. The linear growth rate of the coupled system is $\mathrm{BJ}=(R-\varepsilon)/2$.

The parameters are fitted to monthly anomalies with the quadratic trend removed, with $T$ the Niño-3.4 SST anomaly and $h$ the anomaly of the depth of the 20 $^\circ$C isotherm  averaged over 5$^\circ$S-5$^\circ$N, 120$^\circ$E-80$^\circ$W. The ratio $\xi_T^2/(2|\mathrm{BJ}|)$ is proportional to the stationary variance of a single variable damped at the rate $\mathrm{BJ}$ and forced by white noise of amplitude $\xi_T$ \citep{hasselmann_1976}, and is used as an index of the SST variance that the stochastic forcing sustains against the damping. The period $2\pi/\sqrt{F_1F_2}$ is that of the undamped oscillation of the system \citep{jin_1997}.

The heat budget of the upper ocean is computed following \citet{dinezio_2014} over a layer of fixed thickness $H=100$ m. With the layer mean $\langle X\rangle = H^{-1}\int_{0}^{H} X\,dz$, overbars denoting the monthly climatology, and primes the departures from it, the budget is
\begin{equation}
\begin{aligned}
  \frac{\partial \langle T'\rangle}{\partial t}
  = \frac{Q'}{\rho c_{p} H}
  &- \left\langle \bar{u}\frac{\partial T'}{\partial x} + u'\frac{\partial \bar{T}}{\partial x} + \left(u'\frac{\partial T'}{\partial x}\right)' \right\rangle \\
  &- \left\langle \bar{v}\frac{\partial T'}{\partial y} + v'\frac{\partial \bar{T}}{\partial y} + \left(v'\frac{\partial T'}{\partial y}\right)' \right\rangle \\
  &- \left\langle \bar{w}\frac{\partial T'}{\partial z} + w'\frac{\partial \bar{T}}{\partial z} + \left(w'\frac{\partial T'}{\partial z}\right)' \right\rangle + \mathcal{R},
\end{aligned}
\label{eq:budget}
\end{equation}
where $\rho=1025$ kg m$^{-3}$, $c_{p}=3990$ J kg$^{-1}$ K$^{-1}$, and $\mathcal{R}$ is the residual. The net surface heat flux, positive into the ocean, is
\begin{equation}
  Q = R_{\mathrm{sd}} - R_{\mathrm{su}} + R_{\mathrm{ld}} - R_{\mathrm{lu}} - Q_{\mathrm{lh}} - Q_{\mathrm{sh}},
\end{equation}
where $R_{\mathrm{sd}}$ and $R_{\mathrm{su}}$ are the downward and upward shortwave fluxes, $R_{\mathrm{ld}}$ and $R_{\mathrm{lu}}$ the downward and upward longwave fluxes, and $Q_{\mathrm{lh}}$ and $Q_{\mathrm{sh}}$ the latent and sensible heat fluxes. The vertical velocity is reconstructed from continuity,
\begin{equation}
  w(z) = -\int_{0}^{z}
    \left(\frac{\partial u}{\partial x} + \frac{\partial v}{\partial y}\right) dz',
\end{equation}
with $z$ and $w$ positive downward, and $w(0)=0$. We refer to $\bar{w}\,\partial T'/\partial z$ as the thermocline term, to $u'\,\partial\bar{T}/\partial x$ as the zonal advective feedback, and to $w'\,\partial\bar{T}/\partial z$ as the Ekman feedback. The thermocline term is a temperature tendency due to advection. It differs from the thermocline feedback of the CLIVAR metrics (the regression of SST on sea surface height) and from $F_1$ of the recharge oscillator, which measure the sensitivity of SST to the heat content. Each term is averaged over the Niño-3.4 region, linearly detrended, then regressed on the Niño-3.4 SST anomaly of the same month. Composites are formed over the RONI events. The regression of each term on the SST anomaly measures its contribution to the growth (positive) or damping (negative) of the anomaly, similar to the feedback analysis of the Bjerknes stability index \citep{jin_2006,kim_2011a}.

\subsection{Teleconnections}

Following \citet{planton_2021}, DJF and June-August (JJA) anomalies of SST, precipitation, and Z500 are regressed onto the Niño-3.4 SST anomaly of the same season. Each map is compared with the reanalysis through the pattern correlation, the ratio of spatial standard deviations, and the root-mean-square error (RMSE) normalized by the reference spatial standard deviation. SST and precipitation maps are compared over 60$^\circ$S-60$^\circ$N excluding the equatorial Pacific (15$^\circ$S-15$^\circ$N, 120$^\circ$E-75$^\circ$W), whereas Z500 maps are compared poleward of 20$^\circ$N and 20$^\circ$S.

Extratropical modes of variability are computed as EOFs of monthly Z500 anomalies. The Pacific-North American (PNA) index is the leading EOF over 20$^\circ$-90$^\circ$N, 120$^\circ$E-60$^\circ$W, with its sign set so that positive values correspond to negative height anomalies over the North Pacific and positive anomalies over western Canada \citep{wallace_1981}.

The Southern Annular Mode (SAM) followed by the first and second Pacific-South American patterns (PSA1 and PSA2) are the three leading EOFs over 20$^\circ$-90$^\circ$S \citep{mo_1998,mo_2001,phillips_2014}. PSA1 and PSA2 are also compared as a pair, by rotating the two patterns of each dataset within the plane they span to best match those of the reanalysis, and averaging the correlations of the rotated patterns.

Northern Hemisphere rotated EOFs over 20$^\circ$-90$^\circ$N are computed following \citet{barnston_1987}. The 10 leading EOFs are rotated with the varimax criterion. Each of the six leading ERA5 modes is named after the CPC teleconnection index with which its PC correlates best. The CPC patterns are defined at \url{https://www.cpc.ncep.noaa.gov/data/teledoc/telecontents.shtml}. Only the CPC indices defined in every calendar month are considered. The six modes are the North Atlantic Oscillation (NAO), Polar/Eurasia (POL), Scandinavia (SCA), rotated PNA, West Pacific (WP), and East Atlantic/Western Russia (EA/WR) patterns. The rotated modes of each model are assigned one to one to these six modes by maximum pattern correlation. The spatial pattern of each mode is the regression of Z500 anomalies on its standardized PC. The projection of ENSO onto each mode is measured by the correlation between the DJF mean of its PC and the DJF Niño-3.4 SST anomaly.

The tropical North Atlantic (TNA) index is the mean SST anomaly over 5.5$^\circ$-23.5$^\circ$N, 57.5$^\circ$-15$^\circ$W \citep{enfield_1999}. The TNA and Niño-3.4 anomalies are linearly detrended. Composites of the TNA anomaly, smoothed with a running mean over 3 months, are formed over the RONI events from March-May (MAM) of the event year (0) to September-November (SON) of the following year (+1), and the same anomaly is regressed on the Niño-3.4 anomaly of DJF(0), from December of year (0) to February of year (+1), at lags from $-6$ to $+12$ months, following \citet{enfield_1997}.

Upper level horizontal divergence and its zonal ($\partial u/\partial x$) and meridional ($\partial v/\partial y$) components are computed from monthly winds. SamudrACE provides winds as means over its vertical layers, and we use the layer spanning approximately 125-247 hPa; for the other datasets, winds at 150, 200, and 250 hPa are averaged over the same layer. DJF and JJA regressions of divergence on the Niño-3.4 anomaly of the same season are computed and the DJF $\partial v/\partial y$ averaged over 0$^\circ$-20$^\circ$N, 160$^\circ$E-140$^\circ$W is regressed on the DJF Niño-3.4 anomaly.

\subsection{Statistical significance and sampling variability}

Regression coefficients are tested with a two-sided $t$ test whose degrees of freedom use the effective sample size $n_{\mathrm{eff}} = n\,(1 - r_x r_y)/(1 + r_x r_y)$, where $n$ is the number of seasons or months and $r_x$ and $r_y$ are the autocorrelations of the index and the field at a lag of one season or month \citep{bretherton_1999}. For SamudrACE, the five control runs are pooled. On maps, the false discovery rate is controlled at 0.10 \citep{benjamini_1995,wilks_2016}, and stippling marks grid points where the regression is not significant; on the CMIP6 mean maps, it marks grid points where fewer than 80\% of the models share the sign of the mean. Heat budget regressions are tested at the 5\% level. Relationships across the CMIP6 models are measured with the Spearman rank correlation and tested at the 5\% level. Differences between the SamudrACE and GFDL-CM4 composites of coastal El Niño events are tested at each grid point with a two-sided Welch $t$ test across events, with the false discovery rate controlled at 0.10. Differences of time-mean SST are tested with a two-sided Welch $t$ test on annual means, with the ORAS5 annual means linearly detrended.

The sampling variability of the ENSO characteristics is represented by their distribution over nonoverlapping segments of 50 years of each record, pooled across the five control runs for SamudrACE. For the reanalysis, it is represented by the 5\%-95\% range of each diagnostic over 1000 bootstrap records built from blocks of 20 years drawn at random. The spread of the CMIP6 ensemble is represented by the interquartile and 5\%-95\% ranges across models in strip panels and by the 10th-90th percentile range for curves, and TNA composites are shown with one standard error of the composite mean.

\section{Results}\label{sec:results}

\subsection{Mean state}

\begin{figure}[tbp]
  \centerline{\includegraphics[width=37pc]{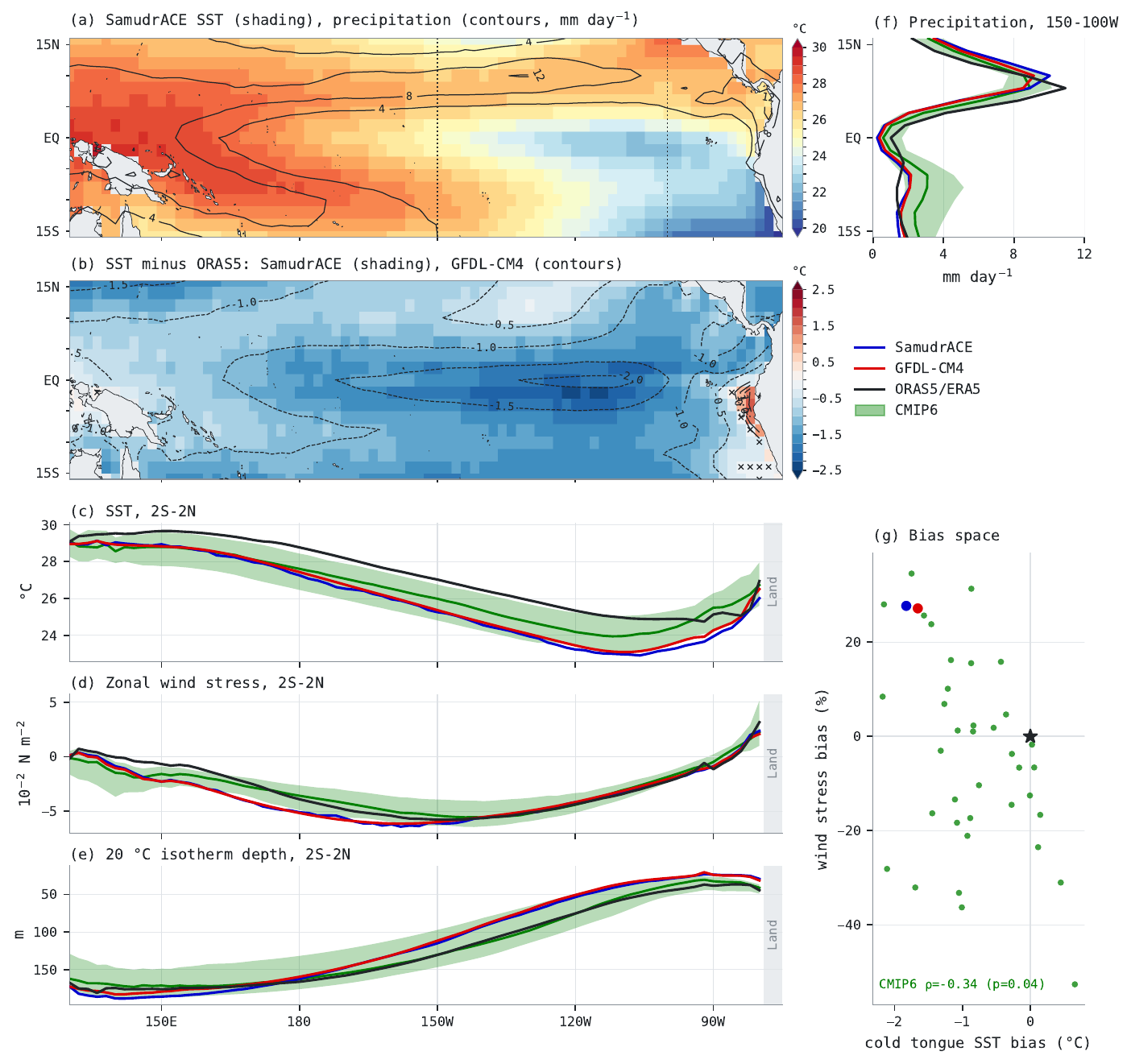}}
  \caption{Tropical Pacific mean state. (a) SST (shading, $^\circ$C) and precipitation (contours at 4, 8, and 12 mm day$^{-1}$) of SamudrACE; dotted lines bound the longitudes averaged in (f). (b) SST minus ORAS5 for SamudrACE (shading, $^\circ$C) and GFDL-CM4 (contours every 0.5$^\circ$C); crosses mark grid points where the difference between SamudrACE and ORAS5 is not significant. (c) SST ($^\circ$C), (d) zonal wind stress (10$^{-2}$ N m$^{-2}$), and (e) depth of the 20$^\circ$C isotherm (m) averaged over 2$^\circ$S-2$^\circ$N, and (f) precipitation (mm day$^{-1}$) averaged over 150$^\circ$-100$^\circ$W, for SamudrACE, GFDL-CM4, the reanalysis (ORAS5 SST and 20$^\circ$C isotherm; ERA5 wind stress and precipitation; 1979-2025), and the median and 10th-90th percentile range of \nCMIP{} CMIP6 piControl simulations. (g) SST bias over 150$^\circ$-90$^\circ$W against the excess strength of the zonal wind stress over 160$^\circ$E-150$^\circ$W relative to ERA5 (\%), with the rank correlation across the CMIP6 models (small circles); the star marks the reanalysis. SamudrACE is the mean of the control runs.}
  \label{fig:mean_state}
\end{figure}

SamudrACE and GFDL-CM4 have nearly the same mean state in the tropical Pacific (Fig. \ref{fig:mean_state}), in agreement with \citet{duncan_2026}. The two models share the same pattern of SST bias relative to the reanalysis, with a cold tongue (Fig. \ref{fig:mean_state}a) that is too cold across most of the basin (Fig. \ref{fig:mean_state}b). Along the equator, the SST of the emulator is on average 0.13$^\circ$C cooler than in GFDL-CM4 (Fig. \ref{fig:mean_state}c), and the two models have a similar structure of wind stress, thermocline depth, and precipitation (Figs. \ref{fig:mean_state}d-f). Between 150$^\circ$W and 90$^\circ$W, the cold tongue of the emulator is about 1.8$^\circ$C colder than in the ocean reanalysis. This bias lies at the extreme end of the CMIP6 ensemble, which is on average 0.8$^\circ$C too cold (Fig. \ref{fig:mean_state}g). The easterly wind stress over the central Pacific is about 30\% stronger than in the atmospheric reanalysis. In response, the 20$^\circ$C isotherm lies deeper in the west and shallower in the east, so that the thermocline slopes more steeply along the equator than in the ocean reanalysis (Figs. \ref{fig:mean_state}d,e). Therefore, differences in the simulation of ENSO between the two models are unlikely to arise from the mean state.

\subsection{ENSO statistics, predictability, and decadal variability}

\begin{figure}[tbp]
  \centerline{\includegraphics[width=30pc]{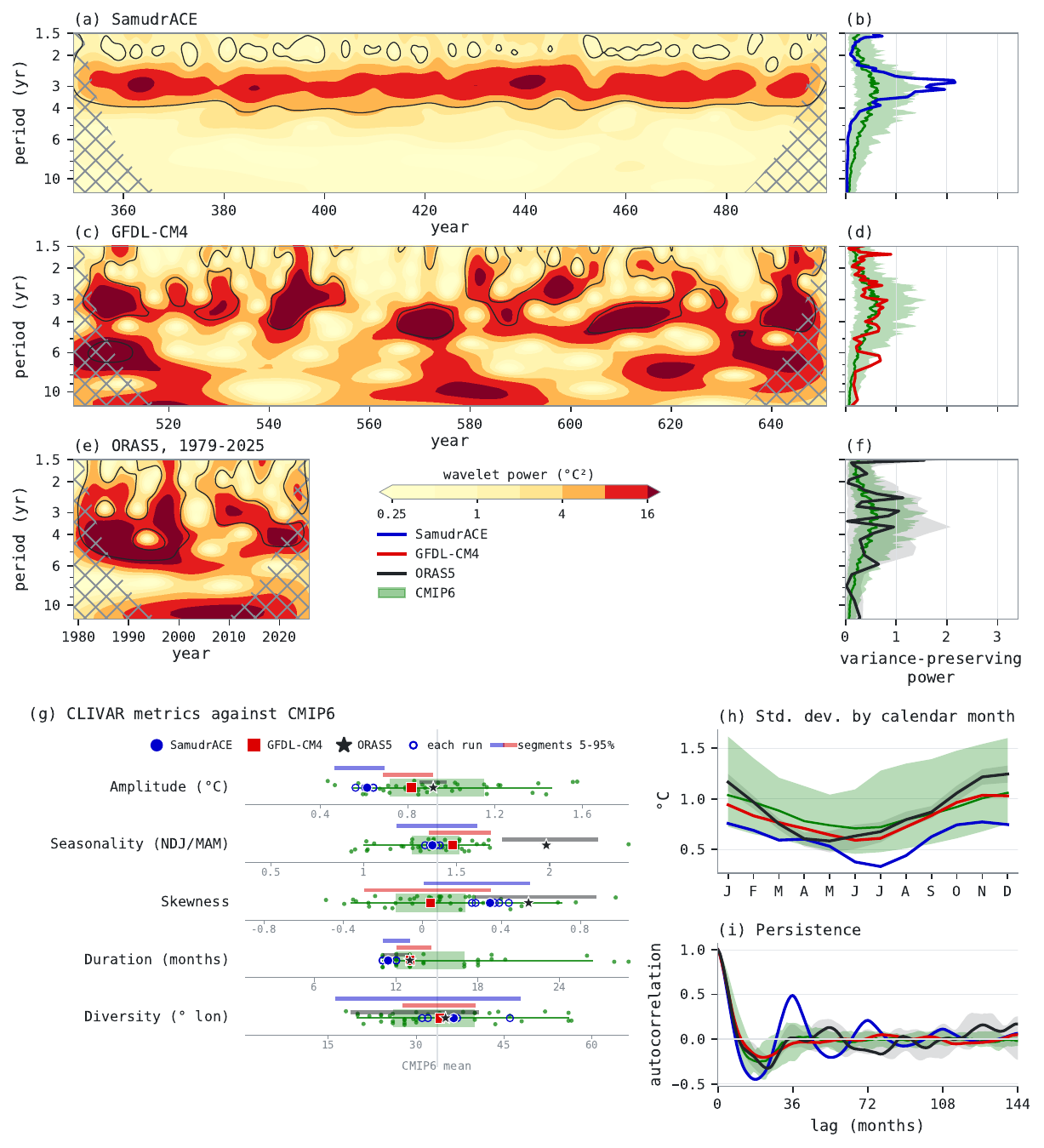}}
  \caption{ENSO characteristics of the Niño-3.4 SST anomaly. Wavelet power ($^\circ$C$^2$) of (a) SamudrACE, averaged over the control runs, and (c) GFDL-CM4 over the last 150 years of each record, and (e) ORAS5 over 1979-2025; black contours enclose power above the 95\% level of a red noise background, and hatching marks the cone of influence. (b, d, f) Variance-preserving power spectra of the full records. (g) CLIVAR metrics, each on its own axis in native units; the axes are aligned at the CMIP6 mean and span $\pm$3 CMIP6 standard deviations, with values beyond this range drawn at its edge. Dots show the \nCMIP{} CMIP6 models, with boxes and lines for their interquartile and 5\%-95\% ranges; markers show SamudrACE, GFDL-CM4, and ORAS5, and bars the 5\%-95\% range of the SamudrACE (blue) and GFDL-CM4 (red) values in nonoverlapping segments of 50 years. (h) Standard deviation of the anomaly for each calendar month ($^\circ$C) and (i) its autocorrelation. SamudrACE in (b, d, f-i) is the mean of the control runs, and shading shows the CMIP6 median and 10th-90th percentile range; gray shading in (f, h, i) and black bars in (g) show the 5\%-95\% bootstrap range of the reanalysis.}
  \label{fig:characteristics}
\end{figure}

SamudrACE simulates a weaker and more regular ENSO than GFDL-CM4 \citep[Fig. \ref{fig:characteristics};][]{duncan_2026}. The variability of the emulator is concentrated at periods near 3 years throughout the record, whereas in GFDL-CM4 and the reanalysis the power spreads over periods of 2-8 years and varies in time (Figs. \ref{fig:characteristics}a-f).

The standard deviation of the Niño-3.4 SST anomaly of the emulator is 0.61$^\circ$C, against 0.82$^\circ$C in GFDL-CM4 and a CMIP6 mean of 0.94$^\circ$C (Fig. \ref{fig:characteristics}g). In most of its segments of 50 years, the amplitude of the emulator is below the lowest segment of GFDL-CM4, so the difference is unlikely to arise from sampling variability. Measured by the ratio of the November-January (NDJ) to the MAM standard deviation, both models lock ENSO to the seasonal cycle less strongly than the reanalysis, with values close to the CMIP6 mean. The two models differ, however, in the asymmetry between warm and cold events. The skewness of the emulator (0.34) is close to the observed value, whereas GFDL-CM4 and most CMIP6 models are nearly symmetric. \citet{duncan_2026} likewise found that La Niña events in the emulator are weaker than in GFDL-CM4. Events in SamudrACE last about 1.5 months less than in its training model, within the range of the reanalysis, while the spread in the longitude of their peak anomaly is about the same. As in GFDL-CM4, the reanalysis, and the CMIP6 models, the variability of the emulator is lowest in boreal summer (Fig. \ref{fig:characteristics}h). Its standard deviation in July is 0.33$^\circ$C, below the CMIP6 range, whereas the lowest monthly values in GFDL-CM4 and the reanalysis are 0.59$^\circ$C and 0.58$^\circ$C. The autocorrelation of the Niño-3.4 index reflects the concentration of variance near 3 years (Fig. \ref{fig:characteristics}i). It reaches $-0.45$ at a lag of 18 months and returns to 0.49 at 36 months, whereas in GFDL-CM4, the CMIP6 median, and the reanalysis it stays near zero at 36 months.

\begin{figure}[tbp]
  \centerline{\includegraphics[width=19pc]{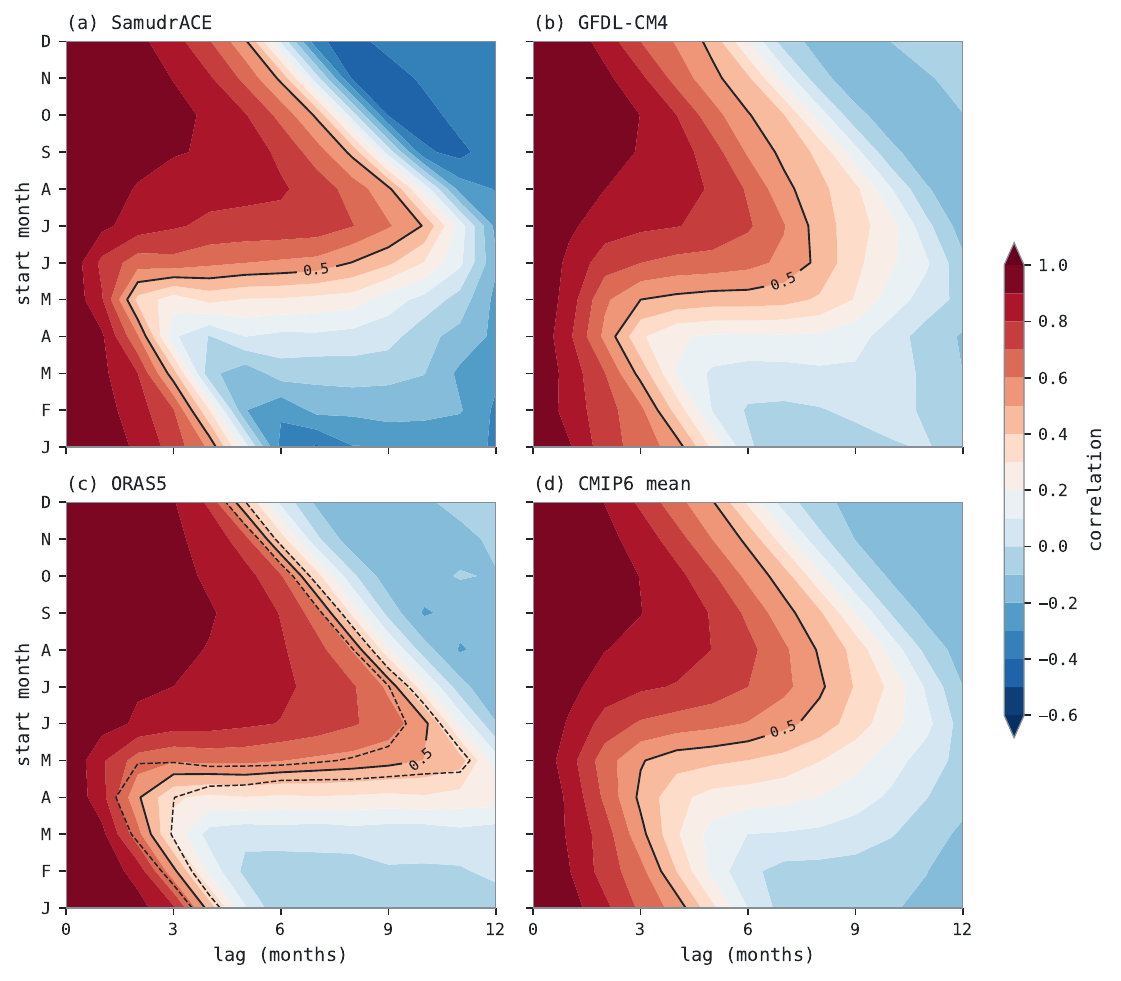}}
  \caption{Correlation of the relative Niño-3.4 SST anomaly by start month and lag for (a) SamudrACE (mean of the control runs), (b) GFDL-CM4, (c) ORAS5 (1979-2025), and (d) the mean of the \nCMIP{} CMIP6 models. Black contours mark a correlation of 0.5; in (c), dashed contours mark it for the 5th and 95th percentiles of the bootstrap correlations of the reanalysis.}
  \label{fig:spb}
\end{figure}

The spring predictability barrier of SamudrACE occurs in the same season as that of GFDL-CM4 and the CMIP6 mean, with the largest loss of correlation into June and July, about a month later than in the reanalysis (Fig. \ref{fig:spb}). This loss is about twice as large as in GFDL-CM4 and within the range of the reanalysis. Anomalies starting after the barrier persist for as long as in the reanalysis. At lags of 6-12 months, the correlation of anomalies starting in boreal winter and spring becomes negative in the emulator, a consequence of its regular oscillation near 3 years. The reduced predictability associated with weaker variability and a more regular oscillation is consistent with \citet{karamperidou_2014}, who found that ENSO events during inactive, more regular periods in a long preindustrial control simulation with CM2.1, the predecessor to GFDL-CM4, were less predictable than events during periods of stronger variance. This interpretation is also supported by \citet{kirtman_1998}, who found greater forecast skill during periods of stronger interannual variability, and by \citet{riveratello_2023a}, who found higher deep-learning predictive skill for strong ENSO events in models with greater ENSO nonlinearity and variance.

\begin{figure}[tbp]
  \centerline{\includegraphics[width=33pc]{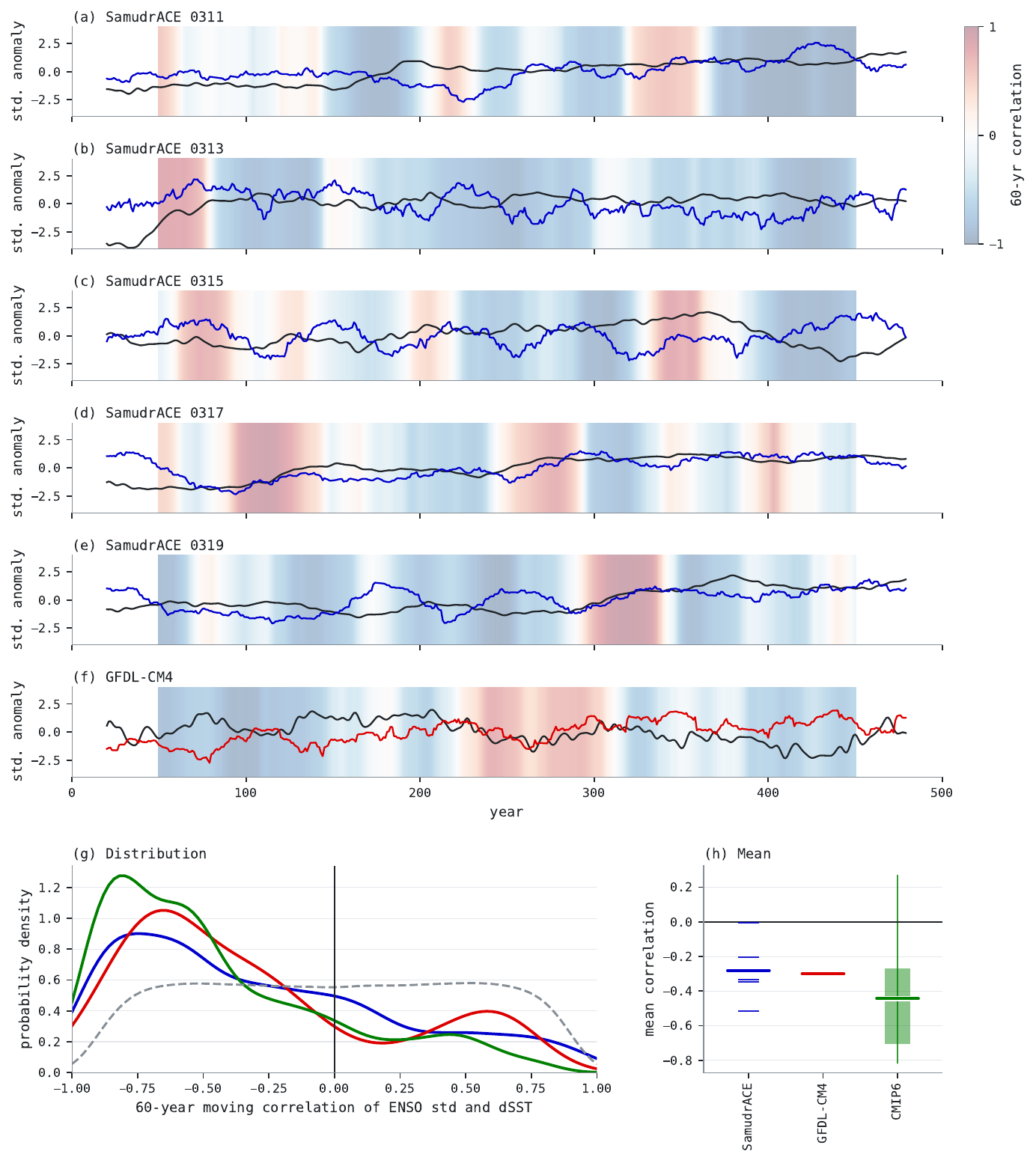}}
  \caption{Relationship between ENSO and the zonal SST gradient. (a-e) SamudrACE control runs 0311, 0313, 0315, 0317, and 0319 and (f) GFDL-CM4: 40-yr moving mean of dSST (black) and 40-yr moving standard deviation of the DJF Niño-3 SST anomaly (color), both standardized, over shading by their 60-yr moving correlation. (g) Distribution of the moving correlations for SamudrACE (control runs pooled), GFDL-CM4, the \nCMIP{} CMIP6 models pooled, and red noise (dashed). (h) Mean of the moving correlations for SamudrACE (mean of the control runs, ticks for each run), GFDL-CM4, and the CMIP6 models, with a box and line for their interquartile and 5\%-95\% ranges.}
  \label{fig:dsst}
\end{figure}

On multidecadal time scales, ENSO variability in SamudrACE is weaker when the zonal SST gradient is stronger, as in GFDL-CM4 (Fig. \ref{fig:dsst}). The moving correlation between the two alternates in sign in both models, but negative values prevail, and the distribution of the correlations is concentrated at negative values, unlike that of red noise (Fig. \ref{fig:dsst}g). The mean correlation of the emulator is close to that of GFDL-CM4 and weaker than the CMIP6 mean (Fig. \ref{fig:dsst}h), and \citet{wyman_2020} found the same prevalence of negative correlations in last millennium simulations. The dSST of the emulator, however, tends to strengthen slowly through its records, whereas that of GFDL-CM4 does not drift (Figs. \ref{fig:dsst}a-f).

\subsection{ENSO diversity}

\begin{figure}[tbp]
  \centerline{\includegraphics[width=39pc]{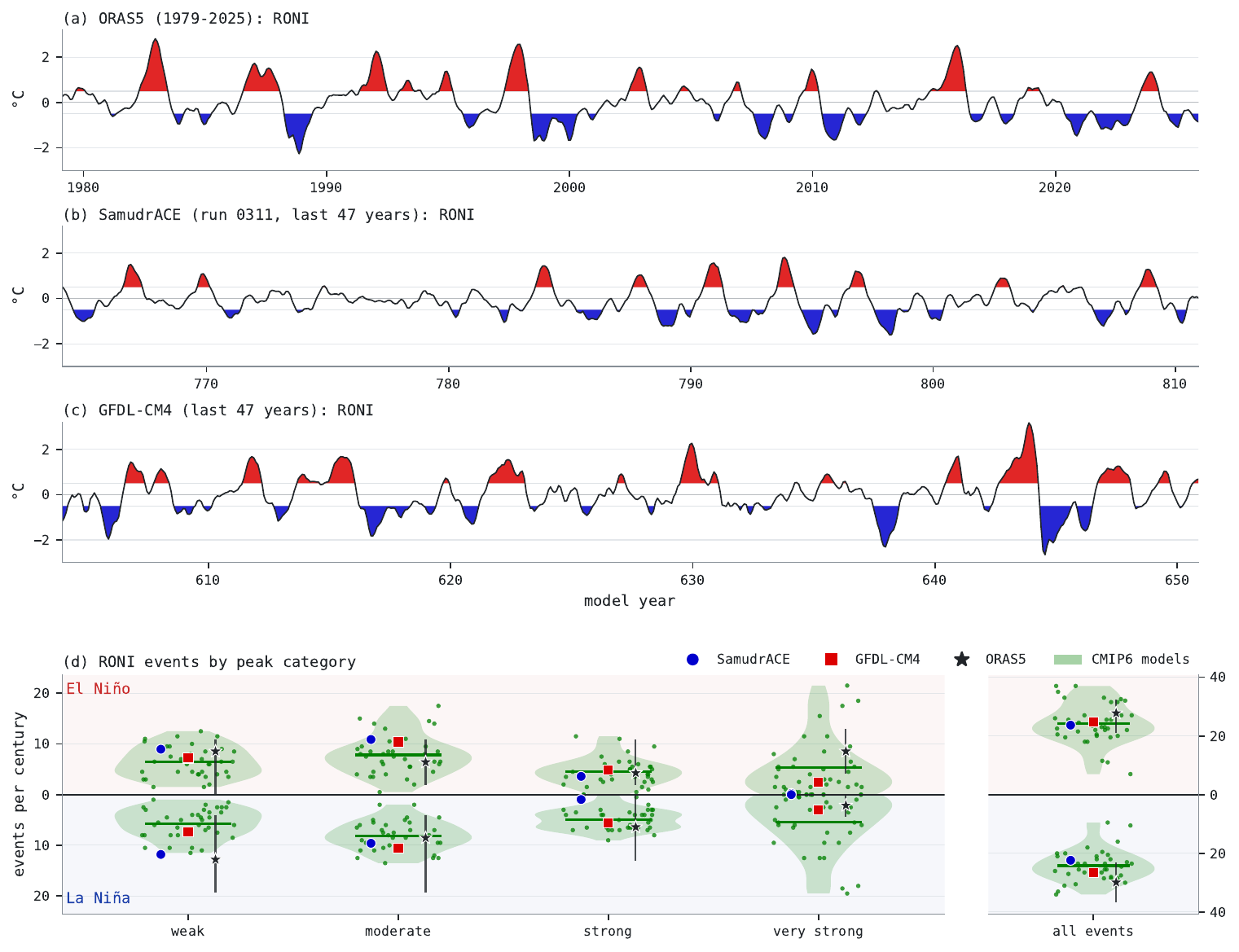}}
  \caption{RONI ($^\circ$C) of (a) ORAS5, 1979-2025, and of the last 47 years of (b) SamudrACE run 0311 and (c) GFDL-CM4; shading marks values beyond $\pm$0.5$^\circ$C. (d) El Niño (above zero) and La Niña (below zero) events per century defined from RONI, by peak category and, at right on its own axis, for all events. Markers show SamudrACE (mean of the control runs), GFDL-CM4, and ORAS5; green dots show the \nCMIP{} CMIP6 models over a violin, with a line at their mean; black lines show the 5\%-95\% bootstrap range of the reanalysis. The same diagnostics from ONI are shown in Fig. S1.}
  \label{fig:oni}
\end{figure}

The emulator shows a regular alternation of warm and cold phases given by its RONI (Figs. \ref{fig:oni}a-c). It produces about 24 El Niño and 22 La Niña events per century, close to GFDL-CM4 and the CMIP6 mean and slightly fewer than in the reanalysis (Fig. \ref{fig:oni}d, right; Fig. S1 for ONI). However, its events rarely become strong. Very strong El Niño events occur 0.2 times per century in the emulator, against 2.4 in GFDL-CM4 and 8.5 in the reanalysis. Strong and very strong La Niña events are similarly scarce, occurring together about once per century, against more than 8 per century in GFDL-CM4 and the reanalysis. Weak events make up the difference, particularly for La Niña. The emulator produces about 12 weak La Niña events per century, as many as the reanalysis, against 7 in GFDL-CM4.

\begin{figure}[tbp]
  \centerline{\includegraphics[width=39pc]{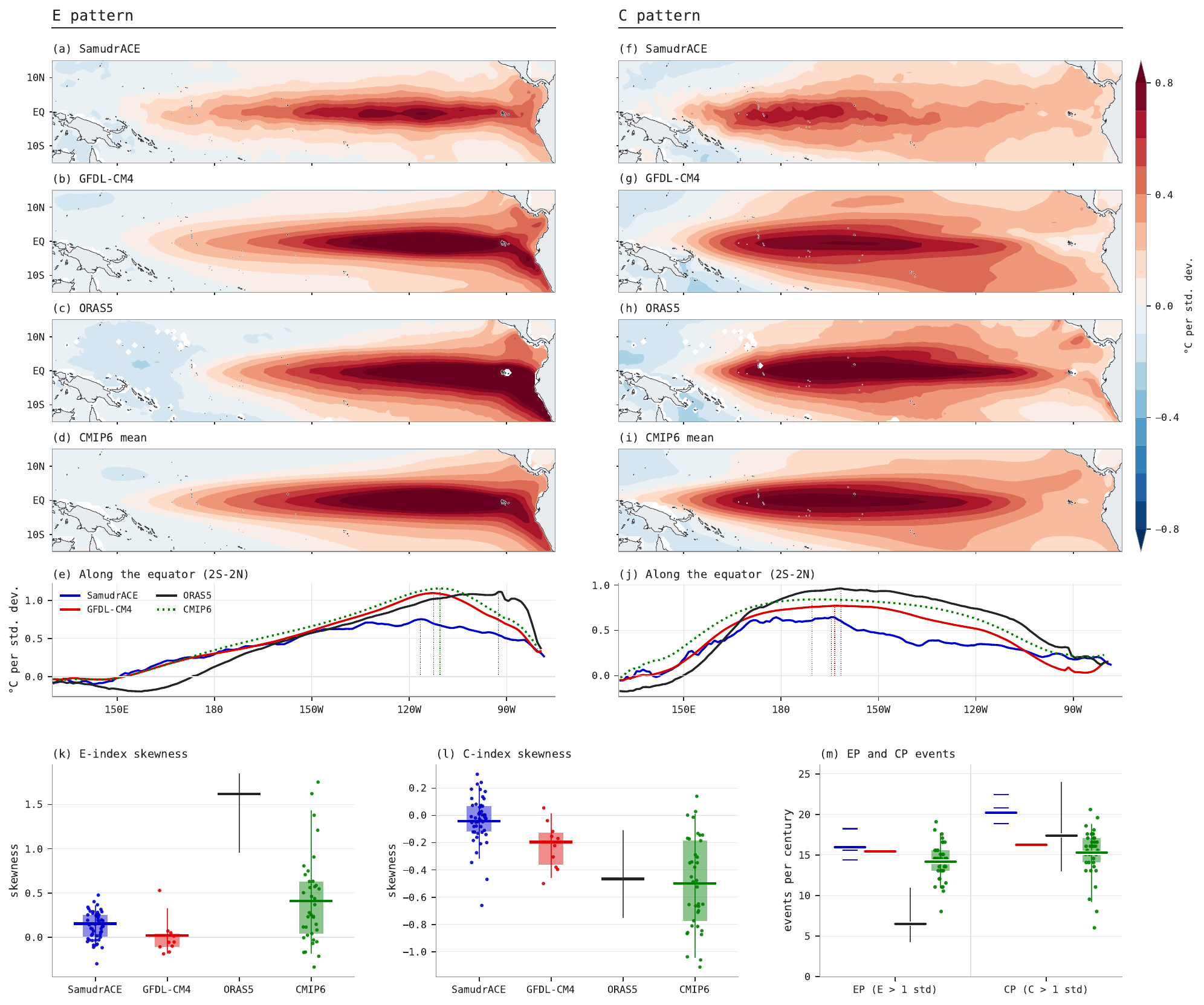}}
  \caption{Regression of the monthly SST anomaly on the standardized (a-d) E and (f-i) C indices ($^\circ$C per standard deviation) for SamudrACE (mean of the control runs), GFDL-CM4, ORAS5 (1979-2025), and the mean of the \nCMIP{} CMIP6 models. (e, j) The same patterns averaged over 2$^\circ$S-2$^\circ$N, with dotted vertical lines at their maxima. (k, l) Skewness of the monthly E and C indices. Heavy bars show the value over the full record, or the ensemble mean for CMIP6; points, boxes, and whiskers show the values in nonoverlapping segments of 50 years, or of individual CMIP6 models, with their interquartile and 5\%-95\% ranges. (m) EP and CP El Niño events per century, shown as in (k, l). Black lines in (k-m) show the 5\%-95\% bootstrap range of the reanalysis.}
  \label{fig:ec}
\end{figure}

The emulator broadly reproduces the spatial patterns of the two ENSO types (Figs. \ref{fig:ec}a-d,f-i). Its E pattern peaks on the equator at around 115$^\circ$W, slightly west of those of GFDL-CM4 and the CMIP6 mean and about 25$^\circ$ west of the ocean reanalysis. The pattern is about 30\% weaker than in its training model (Fig. \ref{fig:ec}e). The C pattern peaks between 160$^\circ$W and 170$^\circ$W in all datasets and is slightly weaker in the emulator than in GFDL-CM4 (Fig. \ref{fig:ec}j). The two indices differ more in their asymmetry (Figs. \ref{fig:ec}k,l). In the ocean reanalysis, the E index is positively skewed (1.62) and the C index negatively skewed. In SamudrACE, the E index is only weakly skewed, as in GFDL-CM4 and most CMIP6 models, even though its Niño-3.4 index is skewed as in the reanalysis. The E index isolates the variability of the eastern Pacific, where the warm anomalies of the emulator are weaker (Fig. \ref{fig:ec}e). Its C index is nearly symmetric, which is rare in the CMIP6 ensemble. The emulator produces as many EP events as GFDL-CM4, about 16 per century, but more CP events than GFDL-CM4, about 20 per century, at the upper end of the CMIP6 ensemble and within the range of the reanalysis (Fig. \ref{fig:ec}m).

\begin{figure}[tbp]
  \centerline{\includegraphics[width=39pc]{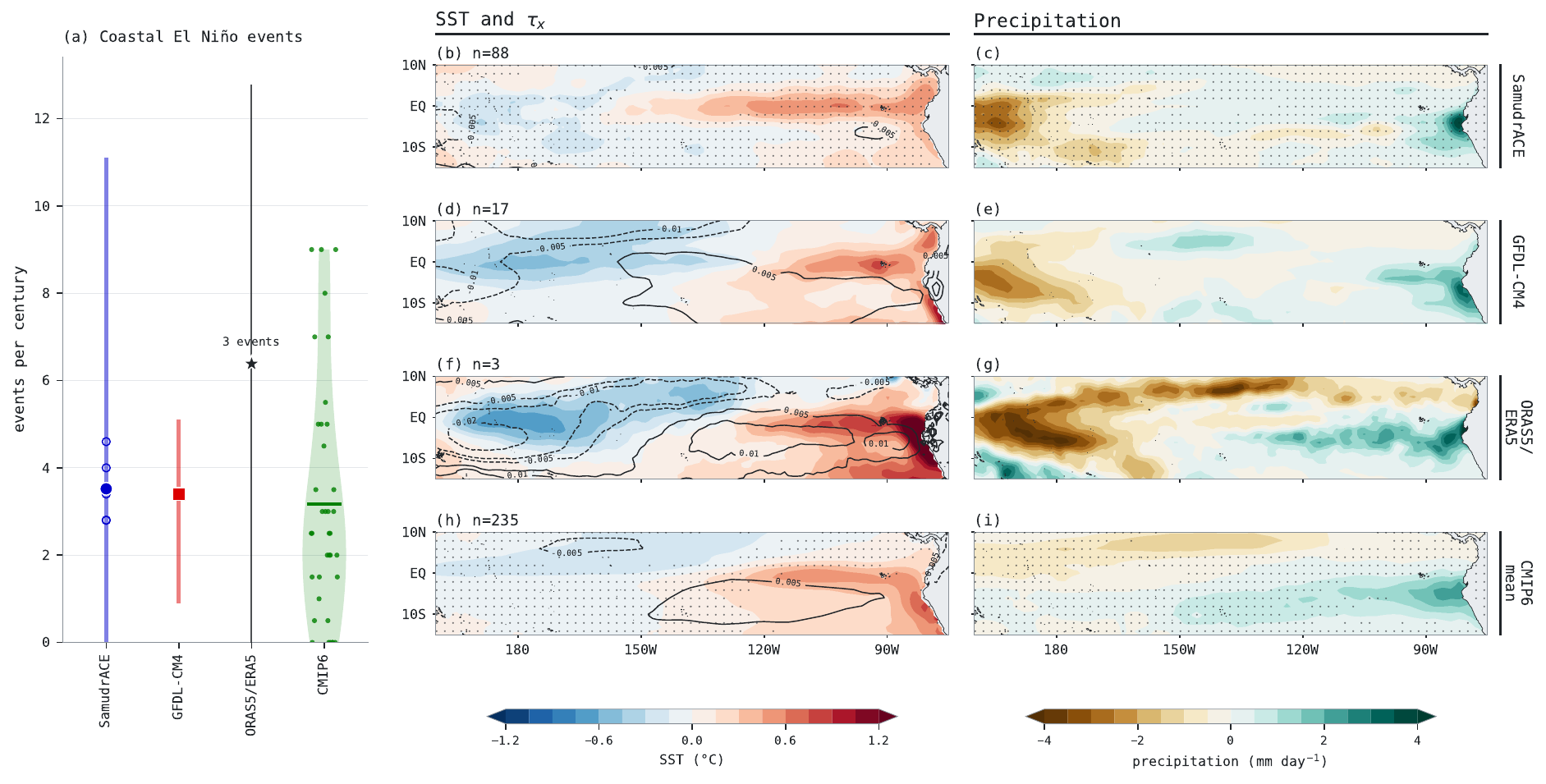}}
  \caption{Coastal El Niño events. (a) Events per century for SamudrACE (mean of the control runs, open circles for each run), GFDL-CM4, ORAS5 with ERA5 precipitation (1979-2025), and the \nCMIP{} CMIP6 models (dots over a violin, with a line at their mean); bars show the 5\%-95\% range of the SamudrACE and GFDL-CM4 rates in nonoverlapping segments of 50 years, and the black line the 5\%-95\% bootstrap range of the reanalysis. (b, d, f, h) FMA composites of relative SST (shading, $^\circ$C) and of the zonal wind stress anomaly (contours at $\pm$0.005, 0.01, and 0.02 N m$^{-2}$, dashed for easterly anomalies), and (c, e, g, i) of the precipitation anomaly (mm day$^{-1}$), for SamudrACE (control runs pooled), GFDL-CM4, the reanalysis, and the mean of the 31 CMIP6 models with at least one event; $n$ is the number of events. In (b, c), dots mark grid points where SamudrACE does not differ significantly from GFDL-CM4; in (h, i), they mark grid points where fewer than 80\% of the models share the sign of the mean.}
  \label{fig:coastal}
\end{figure}

SamudrACE also produces coastal El Niño events, in which SST and precipitation increase off Peru while the Niño-3.4 region stays near normal (Fig. \ref{fig:coastal}). They occur about 3.5 times per century, as in GFDL-CM4 (3.4) and close to the CMIP6 mean (3.2; Fig. \ref{fig:coastal}a). The reanalysis contains three events of this kind (2012, 2017, and 2023) over 1979-2025, a rate of 6.4 per century whose bootstrap range spans 0-13 per century. Over segments of 50 years, the rate in the emulator varies more widely than in GFDL-CM4, from no events to 10 or more per century. The composite precipitation anomaly differs significantly between the two models at only a few grid points (Figs. \ref{fig:coastal}c,e), but the SST anomaly differs in its structure. In GFDL-CM4, the reanalysis, and the CMIP6 mean, the warming is largest along the coast (Figs. \ref{fig:coastal}d,f,h). In SamudrACE, it extends west along the equator to about 150$^\circ$W and is significantly warmer than in GFDL-CM4 between 150$^\circ$W and 120$^\circ$W (Fig. \ref{fig:coastal}b). The emulator also lacks the easterly wind stress anomaly over the western equatorial Pacific that accompanies the events in GFDL-CM4 and the reanalysis (Figs. \ref{fig:coastal}b,d,f).

\begin{figure}[tbp]
  \centerline{\includegraphics[width=39pc]{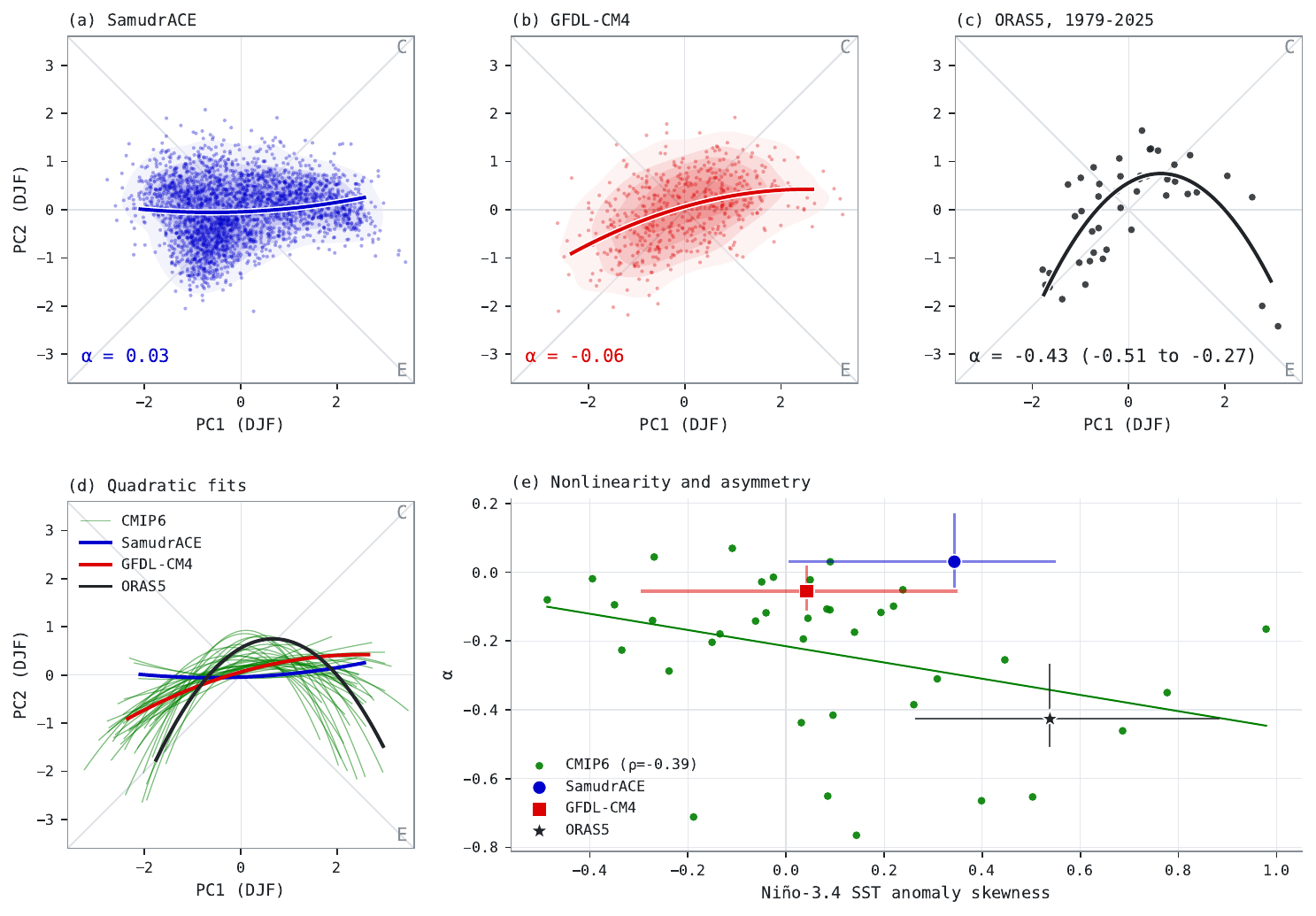}}
  \caption{DJF means of the two leading standardized principal components of tropical Pacific SST anomalies for (a) SamudrACE (control runs pooled), (b) GFDL-CM4, and (c) ORAS5 (1979-2025), over contours of their kernel density in (a, b), with the quadratic fit of Eq. (\ref{eq:alpha}) and its coefficient $\alpha$. The diagonals mark the E and C axes. (d) Quadratic fits over the 1st-99th percentile range of PC1 for each dataset, with one thin line for each of the \nCMIP{} CMIP6 models. (e) $\alpha$ against the skewness of the Niño-3.4 SST anomaly (Fig. \ref{fig:characteristics}g) for the CMIP6 models, SamudrACE, GFDL-CM4, and ORAS5, with the least squares line and the rank correlation across the CMIP6 models; bars show the 5\%-95\% range of both quantities over the segments of 50 years of SamudrACE and GFDL-CM4, and black lines the 5\%-95\% bootstrap range of the reanalysis. The values in parentheses in (c) give the same range for $\alpha$.}
  \label{fig:alpha}
\end{figure}

ENSO in SamudrACE has weak nonlinearity, with a coefficient $\alpha$ of 0.03, against $-0.06$ in GFDL-CM4 and $-0.43$ in the reanalysis (Figs. \ref{fig:alpha}a-c). In the CMIP6 models, $\alpha$ ranges from $-0.76$ to 0.07 with a mean of $-0.23$, which places the emulator at the upper end of the ensemble (Figs. \ref{fig:alpha}d,e). $\alpha$ is positive in most segments of 50 years of the emulator and negative in most segments of GFDL-CM4. Across the CMIP6 ensemble, models with a more positively skewed Niño-3.4 index tend to have a more negative $\alpha$, that is, to be more nonlinear, although the relationship is weak (rank correlation $-0.40$, $p=0.01$; Fig. \ref{fig:alpha}e).

\subsection{Processes driving ENSO}

\begin{figure}[tbp]
  \centerline{\includegraphics[width=27pc]{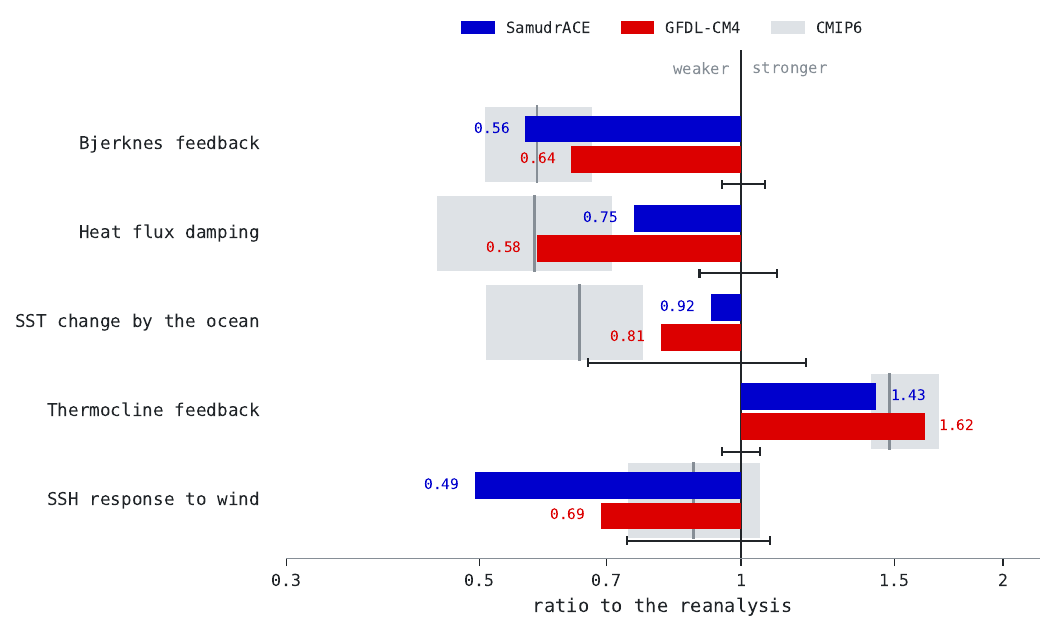}}
  \caption{CLIVAR ENSO process metrics as ratios to the reanalysis (ORAS5 and ERA5): the Bjerknes feedback, the regression of Niño-4 zonal wind stress on Niño-3 SST ($12.9\times10^{-3}$ N m$^{-2}$\,$^\circ$C$^{-1}$ in the reanalysis); the heat flux damping, the regression of Niño-3 net surface heat flux on Niño-3 SST ($-15.2$ W m$^{-2}$\,$^\circ$C$^{-1}$); the SST change driven by the ocean (2.5$^\circ$C); the thermocline feedback, the regression of Niño-3 SST on Niño-3 sea surface height (12.7 $^\circ$C m$^{-1}$); and the response of sea surface height to the wind, the regression of Niño-3 sea surface height on Niño-4 zonal wind stress (2.9 m (N m$^{-2}$)$^{-1}$). Bars start at the reanalysis value (1) and end at the ratio for SamudrACE (mean of the control runs) and GFDL-CM4; gray boxes span the 25th-75th percentiles of the \nCMIP{} CMIP6 models, with a line at the median, and black bars below each metric show the 5\%-95\% bootstrap range of the reanalysis.}
  \label{fig:feedbacks}
\end{figure}

SamudrACE largely reproduces the ENSO feedbacks of its training model (Fig. \ref{fig:feedbacks}). As in GFDL-CM4 and most CMIP6 models, the Bjerknes feedback is weaker and the thermocline feedback stronger than in the reanalysis. The Bjerknes feedback of the emulator is 0.56 times the reanalysis value, against 0.64 in GFDL-CM4 and a CMIP6 median of 0.58, and its thermocline feedback is 1.43 times the reanalysis value, against 1.62 in GFDL-CM4 and 1.48 in the CMIP6 median. The emulator and GFDL-CM4 differ mainly in the heat flux damping and in the response of sea surface height to the winds. The heat flux damping is weaker than in the reanalysis in nearly all simulations, but less so in the emulator, at 0.75 times the reanalysis value against 0.58 in GFDL-CM4 and the CMIP6 median. Its response of sea surface height to the winds is weaker, at 0.49 times the reanalysis value against 0.69 in GFDL-CM4 and 0.88 in the CMIP6 median. The SST change driven by the ocean is closer to the reanalysis in the emulator (0.92 times the reanalysis value) than in GFDL-CM4 (0.81) and the CMIP6 models, although both models lie within the range of the reanalysis.

\begin{figure}[tbp]
  \centerline{\includegraphics[width=39pc]{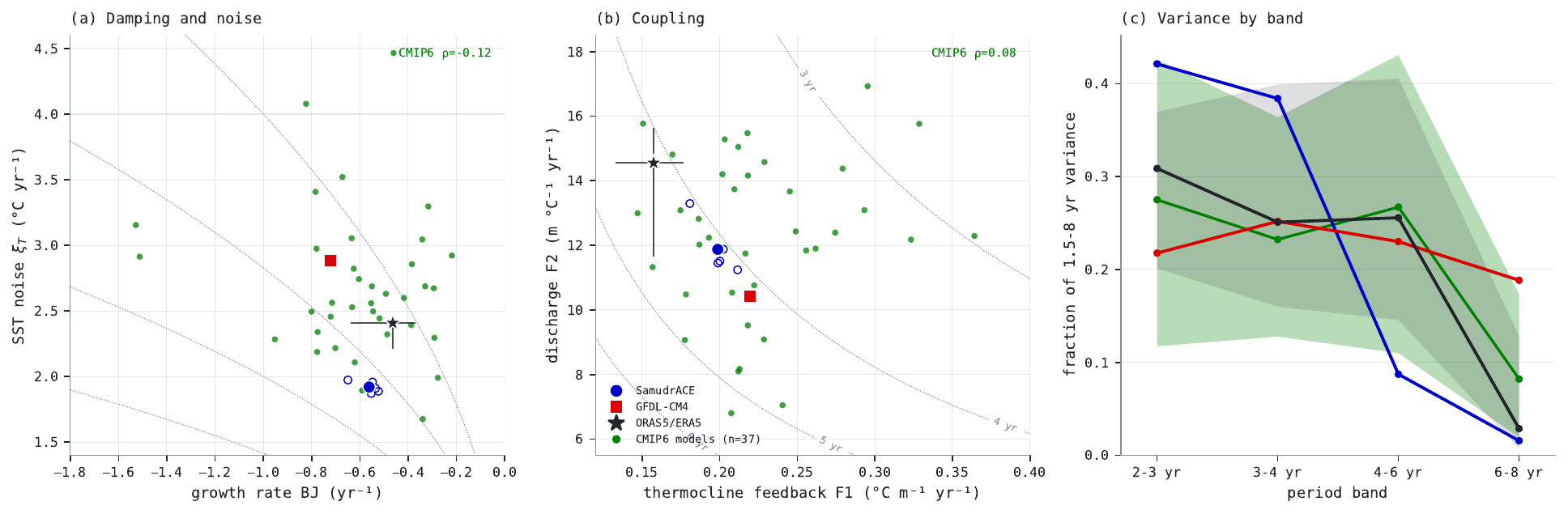}}
  \caption{Recharge oscillator parameters: (a) the growth rate $\mathrm{BJ}$ against the SST noise amplitude $\xi_T$, with dotted lines of constant $\xi_T^2/(2|\mathrm{BJ}|)$, and (b) the thermocline feedback $F_1$ against the discharge $F_2$, with dotted lines of constant $2\pi/\sqrt{F_1F_2}$. Green dots show the \nCMIP{} CMIP6 models, with the rank correlation across them. Markers show SamudrACE (blue, mean of the control runs, open circles for each run), GFDL-CM4 (red), and ORAS5 (black). (c) Fraction of the Niño-3.4 variance between periods of 1.5 and 8 years that falls in each band, for the same datasets and the CMIP6 median with its 10th-90th percentile range (shading). Black lines in (a, b) and gray shading in (c) show the 5\%-95\% bootstrap range of the reanalysis.}
  \label{fig:ro}
\end{figure}

The recharge oscillator fits also place the two models close together (Fig. \ref{fig:ro}). The growth rate of SamudrACE ($-0.56$ yr$^{-1}$) lies within the range of the ocean reanalysis ($-0.46$ yr$^{-1}$) and near the CMIP6 mean ($-0.61$ yr$^{-1}$), and GFDL-CM4 is somewhat more damped ($-0.72$ yr$^{-1}$). The coupling coefficients $F_1$ and $F_2$ of the two models are similar, and their undamped period $2\pi/\sqrt{F_1F_2}$ is near 4 years, as in the reanalysis (Fig. \ref{fig:ro}b). The two models differ mainly in their stochastic forcing. The SST noise of SamudrACE (1.9 $^\circ$C yr$^{-1}$) is weaker than that of GFDL-CM4 (2.9 $^\circ$C yr$^{-1}$) and the reanalysis (2.4 $^\circ$C yr$^{-1}$). Although the emulator is no more damped than GFDL-CM4, its weaker noise sustains about half of the variance index $\xi_T^2/(2|\mathrm{BJ}|)$ of GFDL-CM4 and the reanalysis (dotted lines in Fig. \ref{fig:ro}a). Its interannual variance is concentrated at periods of 2-4 years, with only 10\% at periods of 4-8 years against 28\%-42\% in GFDL-CM4, the reanalysis, and the CMIP6 median (Fig. \ref{fig:ro}c). \citet{duncan_2026} found the same deficit at periods longer than 4 years, both in ENSO and in the interdecadal Pacific oscillation. The fitted oscillator does not account for this regularity, since its undamped period is the same in the two models. El Niño in the emulator instead recurs every 3 years, with more than half of its events following the previous one by exactly 3 years against 20\% in GFDL-CM4 (not shown). The autocorrelation of its Niño-3.4 index accordingly has maxima at lags of 3 and 6 years in all control runs and near 9 years in most, whereas that of GFDL-CM4 stays near zero beyond 3 years (Fig. \ref{fig:characteristics}i). This recurrence is consistent with the locking of ENSO to a subharmonic of the annual cycle \citep{jin_1994,tziperman_1994}.

Across the CMIP6 ensemble, ENSO nonlinearity is related to its stability (Fig. S2). Models with a less damped recharge oscillator have a more negative $\alpha$ (rank correlation $-0.82$). Both quantities also follow ENSO amplitude, as models with a larger Niño-3.4 standard deviation have a less damped oscillator (0.73) and a more negative $\alpha$ ($-0.77$). When the dependence of both on amplitude is removed via linear regression across models, the partial rank correlation between the growth rate and $\alpha$ drops to $-0.59$ and remains significant, so that part of the relationship between stability and nonlinearity reflects ENSO amplitude. SamudrACE is less nonlinear than the CMIP6 models with a similar growth rate (Fig. S2a). Of the two atmospheric feedbacks that contribute to this stability, $\alpha$ decreases as the amplifying Bjerknes feedback strengthens ($-0.57$), whereas the CLIVAR heat flux damping shows no significant relationship (0.26). Since this metric gives only a first estimate of the damping, we examine it further with the heat budget in the following section.

\begin{figure}[tbp]
  \centerline{\includegraphics[width=39pc]{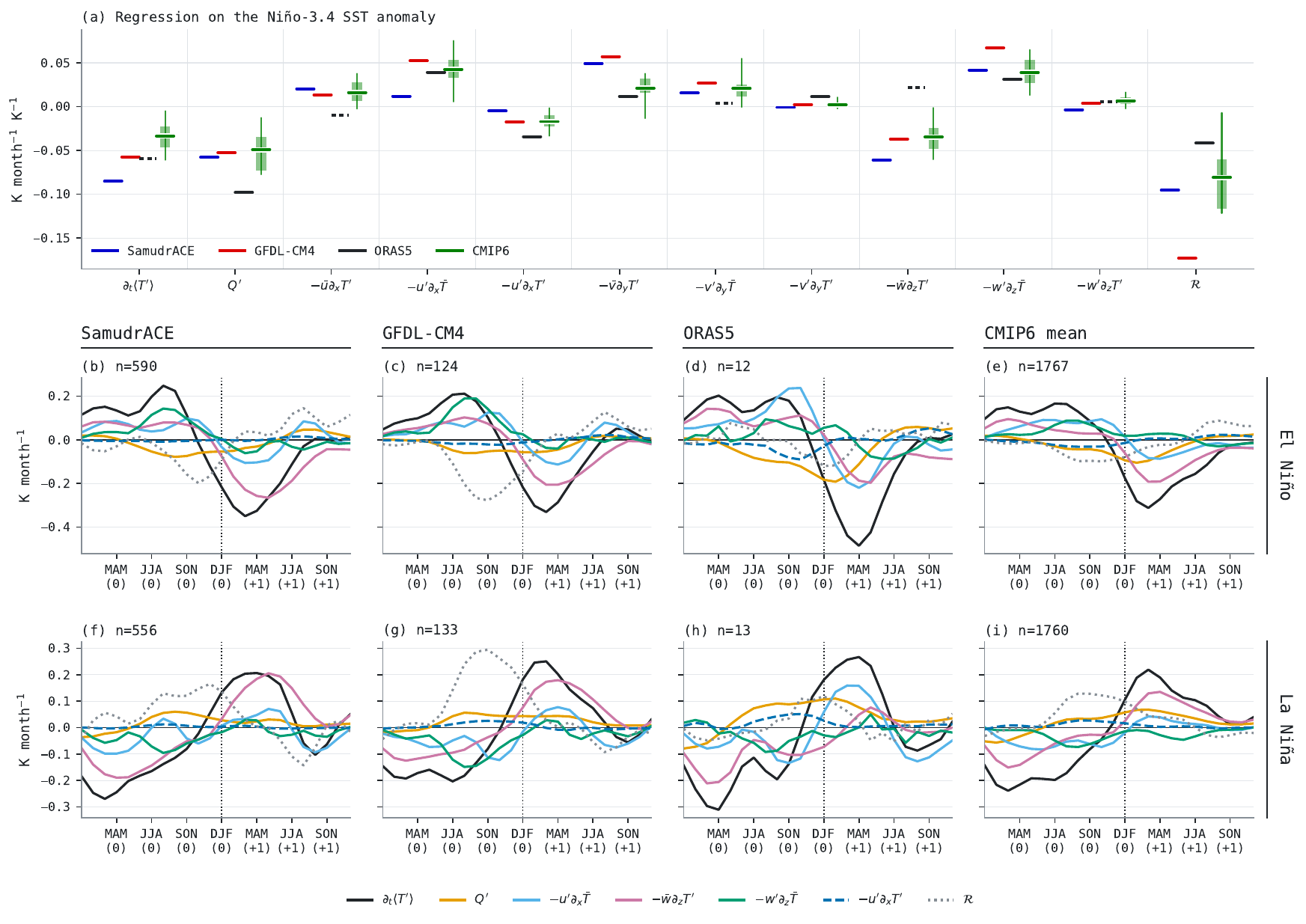}}
  \caption{Heat budget of the upper 100 m of the Niño-3.4 region for SamudrACE, GFDL-CM4, the reanalysis (ORAS5 with ERA5 net surface heat flux; 1979-2025), and \nCMIP{} CMIP6 models. (a) Regression of the tendency and of each term of Eq. (\ref{eq:budget}) on the Niño-3.4 SST anomaly (K month$^{-1}$\,K$^{-1}$); positive values warm the layer; dotted bars mark values that are not significant at the 5\% level, and CMIP6 boxes and whiskers show the interquartile and 5\%-95\% ranges across models. (b-e) El Niño and (f-i) La Niña composites of the tendency, net surface heat flux, zonal advective feedback $u'\,\partial\bar{T}/\partial x$, thermocline term $\bar{w}\,\partial T'/\partial z$, Ekman feedback $w'\,\partial\bar{T}/\partial z$, nonlinear zonal advection, and residual (K month$^{-1}$), smoothed with a running mean over 3 months, from January of the event year (0) to December of the following year (+1); dotted lines mark DJF(0). CMIP6 composites are the mean of the model composites; $n$ is the number of events.}
  \label{fig:budget}
\end{figure}

The resolved terms of the heat budget follow the temperature tendency in SamudrACE, GFDL-CM4, and the ocean reanalysis. Their sum correlates with the tendency at about 0.8. The residual is nonetheless large, since it includes the heat transport by submonthly variability such as tropical instability waves. Its regression on the Niño-3.4 SST anomaly exceeds most resolved terms in the two models and is smaller in the reanalysis (Fig. \ref{fig:budget}a). Among the resolved terms, the largest difference from GFDL-CM4 is a weaker zonal advective feedback $-u'\,\partial\bar{T}/\partial x$ in the emulator, which is also weaker than in the reanalysis. Its Ekman feedback $-w'\,\partial\bar{T}/\partial z$ is also weaker than in GFDL-CM4, but closer to the reanalysis and the CMIP6 mean. The thermocline term $-\bar{w}\,\partial T'/\partial z$, the advection of the anomalous vertical temperature gradient by the mean upwelling, damps warm anomalies in both models, more strongly in the emulator than in GFDL-CM4 and the CMIP6 mean. In the reanalysis it reinforces them, the largest departure of the models from the reanalysis among the resolved terms. Nonlinear zonal advection $-u'\,\partial T'/\partial x$ is weak in the emulator, near the low end of the CMIP6 ensemble. The surface heat flux term of the emulator resembles that of GFDL-CM4, and in both models it damps anomalies at 55\%-60\% of the rate in the reanalysis. Across the CMIP6 ensemble, this term has a significant rank correlation of 0.38 with $\alpha$, so that models with stronger thermodynamic damping are more nonlinear, as \citet{karamperidou_2017} found from a heat budget of CMIP5 models. Unlike the CLIVAR heat flux feedback, the surface heat flux term of the heat budget is no closer to the reanalysis in the emulator than in GFDL-CM4.

The composites show how these terms act through the life cycle of events (Figs. \ref{fig:budget}b-i). El Niño grows mainly in boreal summer and fall of year 0, when the Ekman feedback drives most of the warming in SamudrACE and GFDL-CM4 (Figs. \ref{fig:budget}b,c). In the reanalysis, zonal advection dominates this growth, with smaller and comparable contributions from the thermocline term and the Ekman feedback, and the surface heat flux increasingly damps the event (Fig. \ref{fig:budget}d). The CMIP6 mean lies between the two, with zonal advection slightly exceeding the Ekman feedback (Fig. \ref{fig:budget}e). Earlier in the year, the thermocline term provides most of the initial warming in all datasets. The development of La Niña differs more between the models. The thermocline term drives most of the cooling in SamudrACE through year 0 (Fig. \ref{fig:budget}f), whereas the Ekman feedback dominates in GFDL-CM4 from boreal summer (Fig. \ref{fig:budget}g). From this season onwards, the thermocline term, zonal advection, and the Ekman feedback contribute comparably in the reanalysis and the CMIP6 mean (Figs. \ref{fig:budget}h,i).

The thermocline term also governs the decay of events in both models. After the El Niño peak, the upper 100 m of the Niño-3.4 region cools at a similar rate in SamudrACE and GFDL-CM4, slightly slower than in the reanalysis. In both models, the thermocline term drives most of this cooling from January-March [JFM(+1)] onward, with smaller contributions from zonal advection and a weak surface heat flux (Figs. \ref{fig:budget}b,c). In the reanalysis, the surface heat flux leads the cooling in DJF(0), zonal advection takes over in FMA(+1), and the thermocline term becomes comparable to it from MAM(+1) (Fig. \ref{fig:budget}d). The CMIP6 mean lies between the two, with the thermocline term leading the cooling and the surface heat flux providing a larger contribution than in the two models (Fig. \ref{fig:budget}e). During La Niña decay, the thermocline term likewise drives most of the warming in the two models and the CMIP6 mean (Figs. \ref{fig:budget}f,g,i), whereas in the reanalysis it remains small and zonal advection and the surface heat flux provide most of the warming (Fig. \ref{fig:budget}h). The residual accounts for a substantial part of the warming during La Niña decay, in the models and in the reanalysis.

\subsection{Teleconnections}

\begin{figure}[tbp]
  \centerline{\includegraphics[width=39pc]{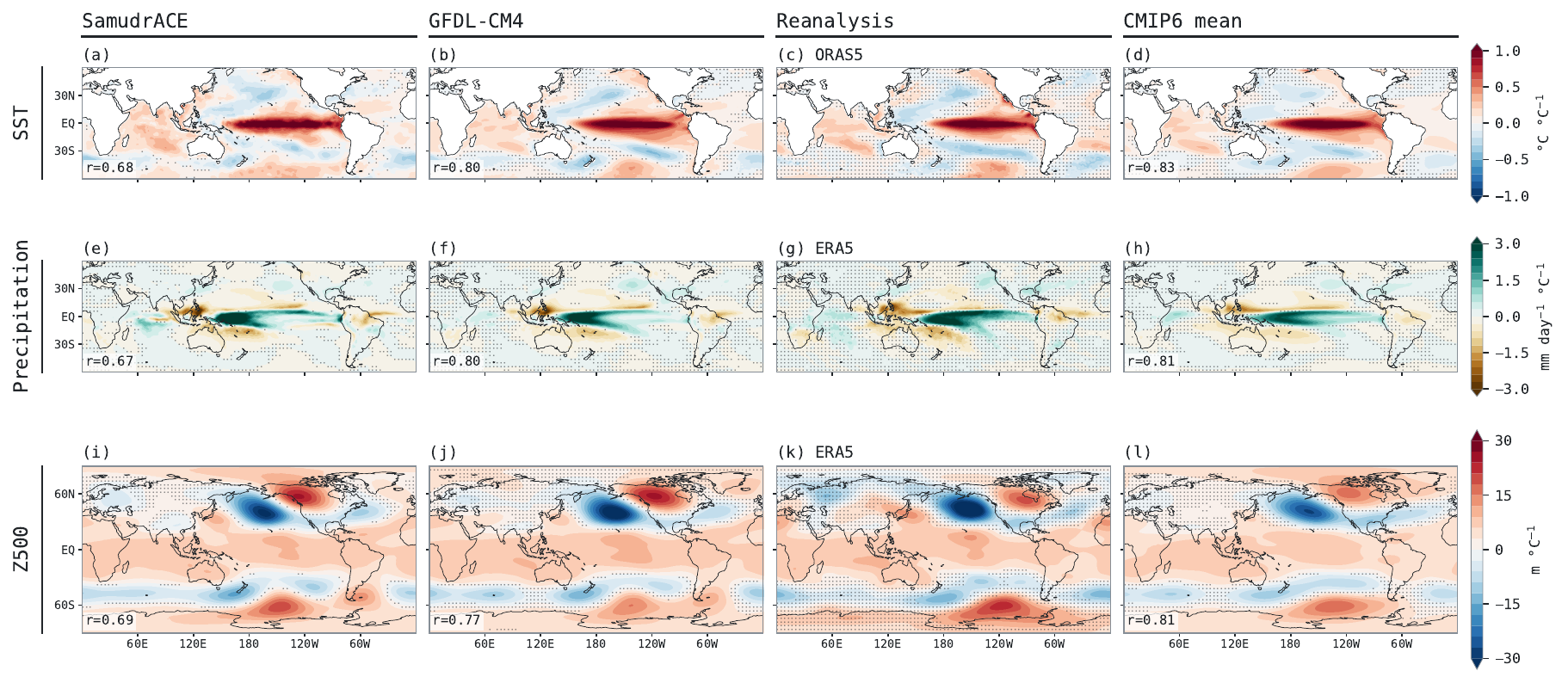}}
  \caption{Regression of DJF (a-d) SST ($^\circ$C\,$^\circ$C$^{-1}$), (e-h) precipitation (mm day$^{-1}$\,$^\circ$C$^{-1}$), and (i-l) Z500 (m\,$^\circ$C$^{-1}$) anomalies on the DJF Niño-3.4 SST anomaly for SamudrACE (mean of the control runs), GFDL-CM4, the reanalysis (ORAS5 SST; ERA5 precipitation and Z500; 1979-2025), and the mean of the \nCMIP{} CMIP6 models. The number in each model panel is the pattern correlation with the reanalysis. In (a-c), (e-g), and (i-k), stippling marks grid points where the regression is not significant; in (d), (h), and (l), it marks grid points where fewer than 80\% of the CMIP6 models share the sign of the ensemble mean.}
  \label{fig:maps_djf}
\end{figure}

\begin{figure}[tbp]
  \centerline{\includegraphics[width=32pc]{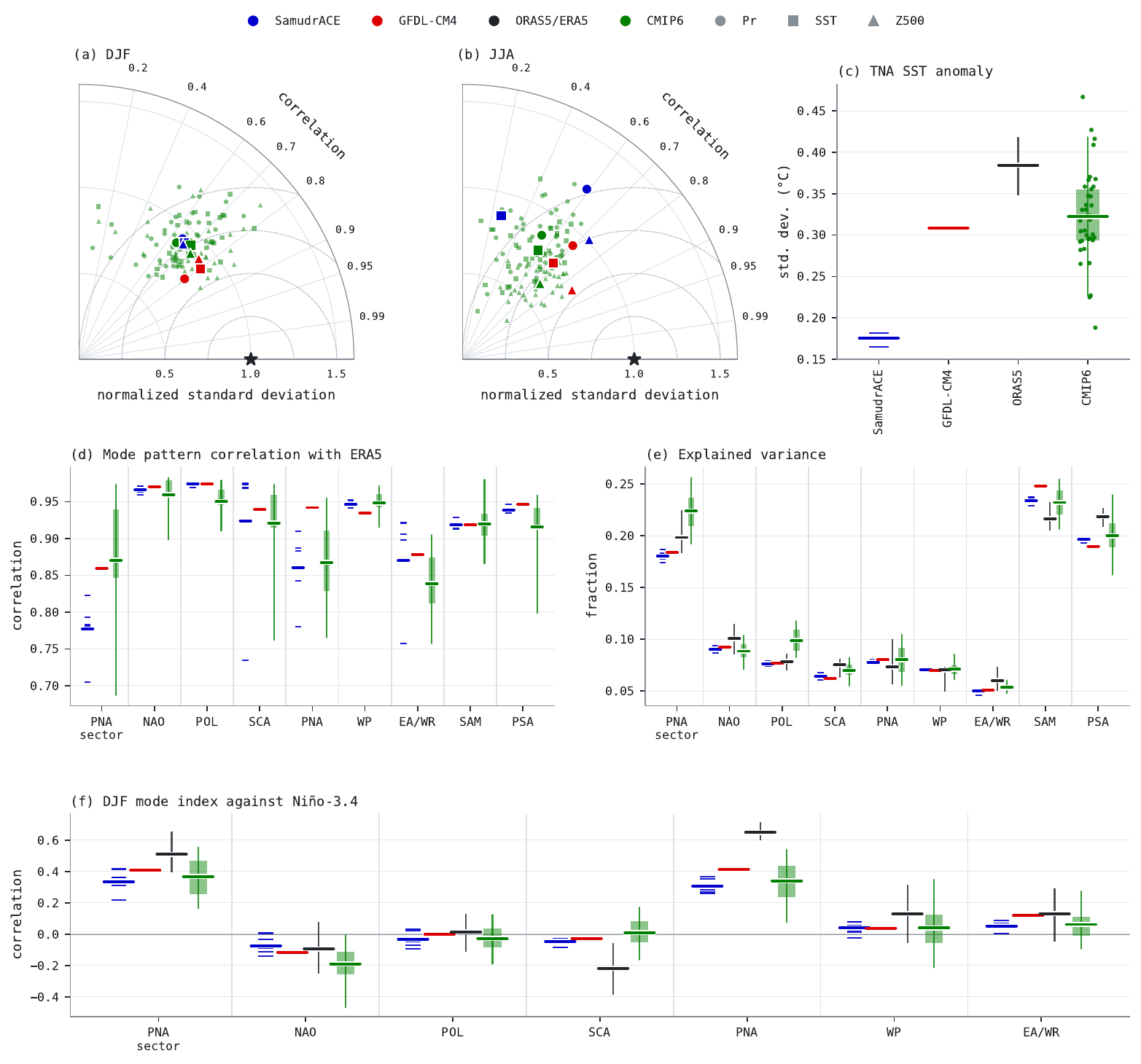}}
  \caption{ENSO teleconnection and Z500 mode scores for SamudrACE, GFDL-CM4, the reanalysis, and CMIP6. Taylor diagrams of the (a) DJF and (b) JJA regression maps of precipitation (Pr, circles), SST (squares), and Z500 (triangles) on Niño-3.4 (Figs. \ref{fig:maps_djf} and \ref{fig:maps_jja}): the angle gives the pattern correlation with the reanalysis and the radius the ratio of the spatial standard deviation to that of the reanalysis (star). Dotted arcs mark centered RMSE of 0.25, 0.5, 0.75, and 1 in units of the reference standard deviation. SamudrACE is the mean of the control runs; small CMIP6 markers show individual models and the large marker the ensemble median. (c) Standard deviation of the linearly detrended TNA SST anomaly ($^\circ$C). (d) Pattern correlation of each Z500 mode with ERA5 and (e) fraction of variance explained by each mode; for PSA, (d) gives the mean correlation of PSA1 and PSA2 after rotating them to best match the reanalysis, and (e) their combined fraction of variance. (f) Correlation of the DJF mean principal component of each Northern Hemisphere mode with DJF Niño-3.4. In (c-f), horizontal bars mark values over the full record, thin ticks each SamudrACE run, and CMIP6 boxes and whiskers the interquartile and 5\%-95\% ranges across models, with one point per model in (c). Black lines in (c, e, f) show the 5\%-95\% bootstrap range of the reanalysis.}
  \label{fig:teleconnections}
\end{figure}

\begin{figure}[tbp]
  \centerline{\includegraphics[width=39pc]{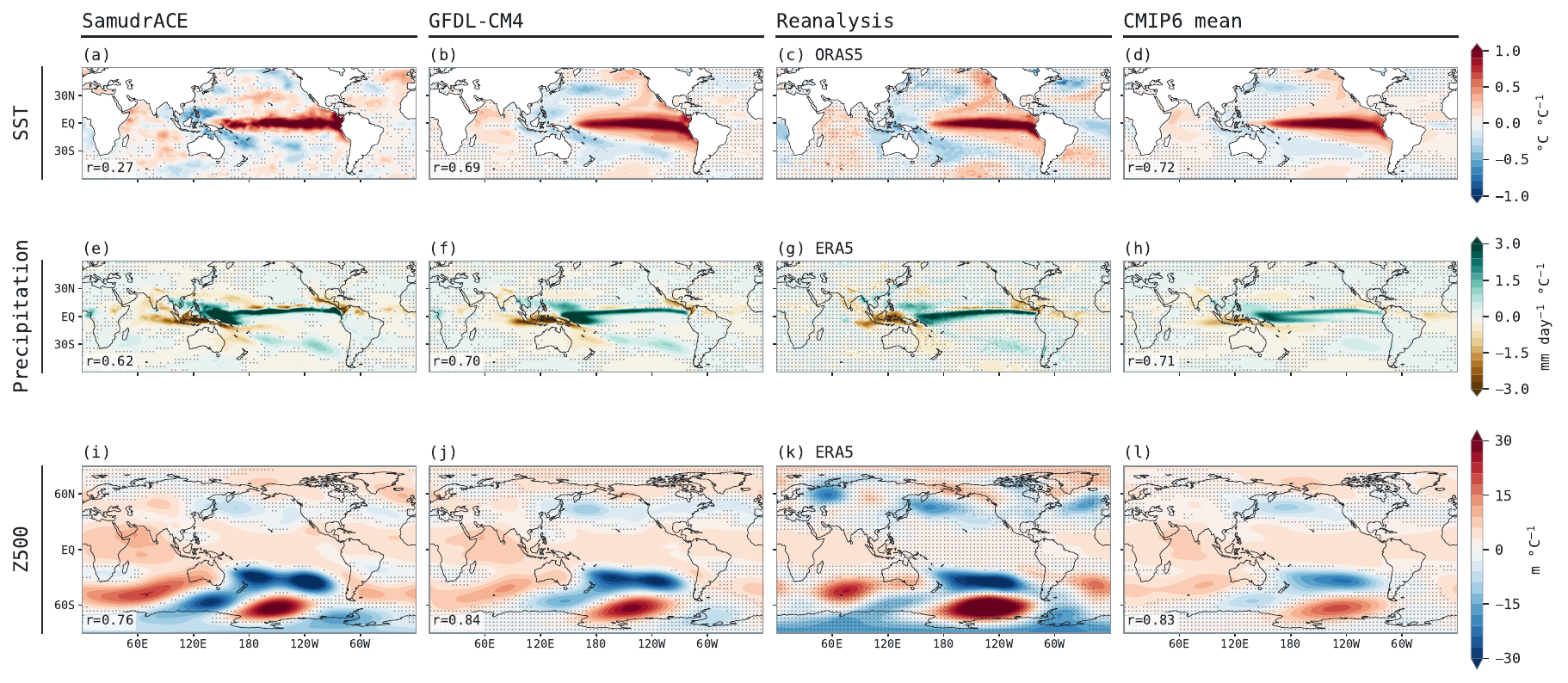}}
  \caption{As in Fig. \ref{fig:maps_djf}, but for JJA anomalies regressed on the JJA Niño-3.4 SST anomaly.}
  \label{fig:maps_jja}
\end{figure}

In boreal winter, SamudrACE reproduces the ENSO teleconnections less closely than GFDL-CM4 and the CMIP6 mean (Fig. \ref{fig:maps_djf}). In both models, the increase in rainfall over the equatorial Pacific is concentrated west of the date line, most strongly in the emulator, whereas in the reanalysis it extends from the date line to about 120$^\circ$W (Figs. \ref{fig:maps_djf}e-g). In the Northern Hemisphere, both models produce the PNA wave train, with the high over North America west of its position in the reanalysis (Figs. \ref{fig:maps_djf}i-k). The large-scale structure of the responses of the emulator follows that of GFDL-CM4, as \citet{duncan_2026} found for precipitation. Outside the equatorial Pacific, the maps of SST, precipitation, and Z500 of the emulator correlate with the reanalysis at about 0.7, against about 0.8 in GFDL-CM4 and the CMIP6 mean (Figs. \ref{fig:maps_djf}a-l), and their amplitudes are slightly weaker than in the reanalysis (Fig. \ref{fig:teleconnections}a). The DJF regressions of the emulator differ significantly from those of GFDL-CM4 over most of the ocean for SST, but mainly over the equatorial Pacific for precipitation and over the North Pacific and North America for Z500 (Fig. S3). In boreal summer, the emulator departs further from GFDL-CM4 (Fig. S4). Its SST regression correlates with the reanalysis at only 0.27, against 0.69 in GFDL-CM4 (Figs. \ref{fig:maps_jja}a-c), at the low end of the CMIP6 models (Fig. \ref{fig:teleconnections}b). Its precipitation and Z500 patterns match the reanalysis about as well as those of the CMIP6 models, but their amplitudes differ. The precipitation response is 1.2 times as strong as in the reanalysis, above the CMIP6 range (Figs. \ref{fig:maps_jja}e-h), and the Z500 response has nearly the observed amplitude, which GFDL-CM4 and the CMIP6 models underestimate (Figs. \ref{fig:maps_jja}i-l).

SamudrACE also reproduces the main extratropical modes of Z500 variability (Figs. \ref{fig:teleconnections}d,e, S5, and S6). In the Northern Hemisphere, its NAO, POL, SCA, and WP patterns correlate with those of the reanalysis at 0.92 or more, close to GFDL-CM4 and the CMIP6 models (Fig. \ref{fig:teleconnections}d). The PNA sector EOF and the rotated PNA and EA/WR patterns match the reanalysis less closely, with correlations of 0.78-0.87. For both PNA patterns, this is below GFDL-CM4, whereas the EA/WR pattern of the emulator matches the reanalysis as well as that of GFDL-CM4. Most modes explain about the same fraction of the variance as in the reanalysis (Fig. \ref{fig:teleconnections}e). The PNA sector EOF, the SCA, and the PSA pair explain slightly less, as do the SCA and PSA of GFDL-CM4. In the Southern Hemisphere, the SAM of the emulator is also close to that of the reanalysis (Figs. S7a-d), but the two PSA patterns are not. Averaged over the control runs, each correlates with its counterpart at only about 0.5, with a wide spread between runs, against more than 0.9 in GFDL-CM4. PSA1 and PSA2 explain similar fractions of the variance, so an EOF analysis can return any rotation of the two patterns within the plane they span \citep{north_1982}, and the pair is better compared as a whole. After rotating the two PSA patterns of the emulator to best match those of the reanalysis, they correlate at 0.94, close to GFDL-CM4 (0.95; Fig. \ref{fig:teleconnections}d; Figs. S7e-l). Rotated to best match those of GFDL-CM4, they correlate at 0.99. The emulator therefore produces the same PSA patterns as its training model.

In boreal winter, ENSO projects mainly onto the PNA in all datasets (Fig. \ref{fig:teleconnections}f). The DJF PNA index correlates with Niño-3.4 at 0.51 in the reanalysis, against 0.33 in SamudrACE, 0.41 in GFDL-CM4, and 0.37 in the CMIP6 mean. Some segments of 46 winters of both models reach the reanalysis value (not shown), so this difference is within sampling variability. The rotated PNA is more closely related to ENSO in the reanalysis (0.65), at the upper end of the CMIP6 models, and no segment of 46 winters of SamudrACE (0.31) or GFDL-CM4 (0.41) reaches this value (not shown). The response to ENSO differs from the PNA pattern of internal variability \citep{straus_2002}, so its correlation with the PNA depends on how the pattern is defined. The other rotated modes are only weakly related to ENSO in all datasets.

\begin{figure}[tbp]
  \centerline{\includegraphics[width=33pc]{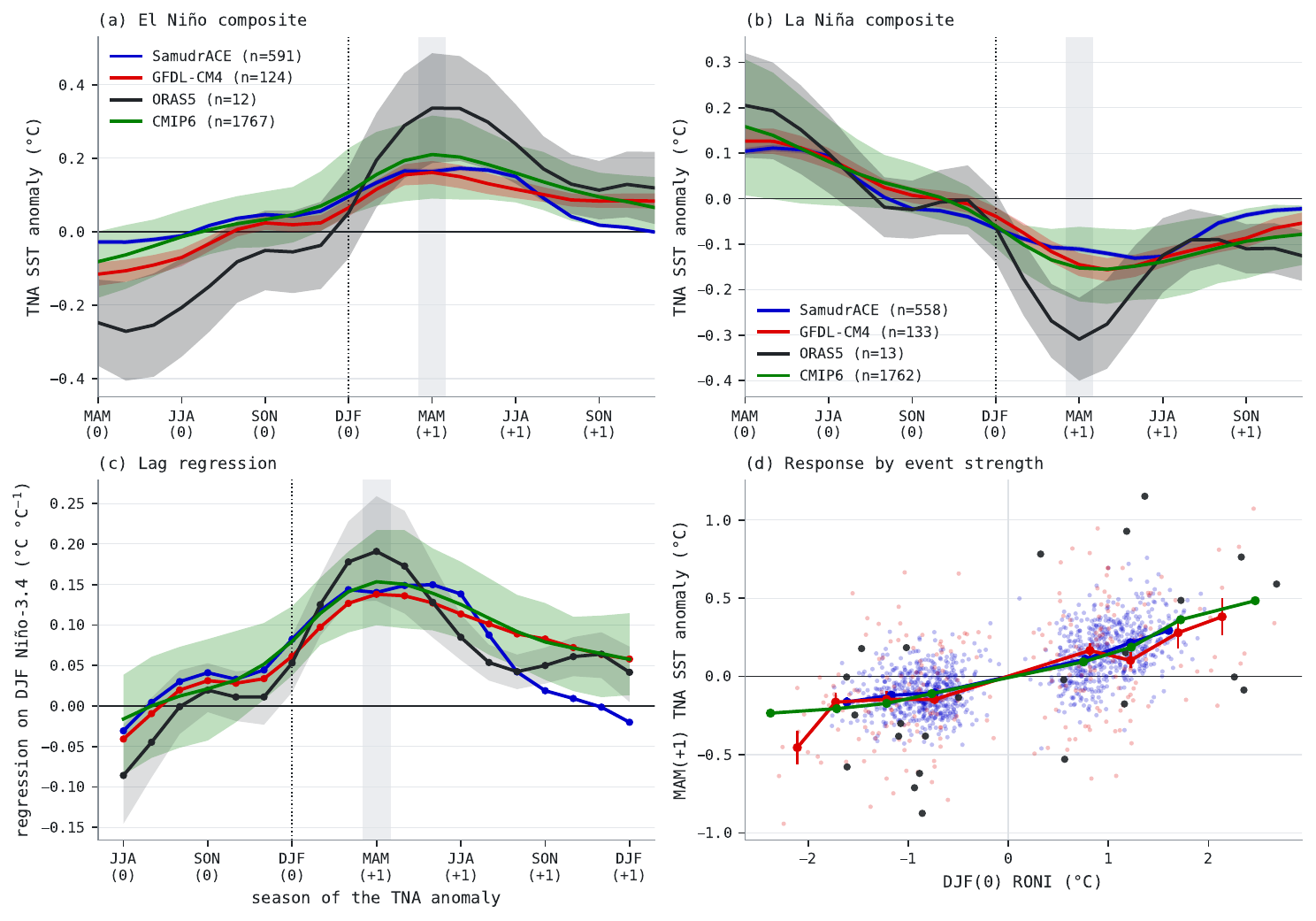}}
  \caption{TNA SST anomaly ($^\circ$C) associated with ENSO for SamudrACE (control runs pooled), GFDL-CM4, ORAS5 (1979-2025), and \nCMIP{} CMIP6 models. Composites of the TNA anomaly smoothed with a running mean over 3 months for (a) El Niño and (b) La Niña events, from MAM(0) to NDJ(+1); shading represents one standard error of the composite mean, and $n$ is the number of events. (c) Regression of the TNA anomaly on the DJF(0) Niño-3.4 anomaly ($^\circ$C\,$^\circ$C$^{-1}$). (d) MAM(+1) TNA anomaly of each event against its DJF(0) RONI ($^\circ$C), with lines joining the means over the weak, moderate, strong, and very strong ranges of the DJF(0) RONI and bars for their standard error; ORAS5 events are shown without means. Gray bands mark MAM(+1), and dotted lines mark DJF(0), when ENSO events peak. The CMIP6 line shows the ensemble mean, and shading the 10th-90th percentile range across models; in (d), only the means of the pooled CMIP6 events are shown. Gray shading in (c) shows the 5\%-95\% bootstrap range of the reanalysis.}
  \label{fig:tna}
\end{figure}

The tropical Atlantic varies weakly in SamudrACE, with a TNA SST standard deviation of 0.18$^\circ$C, below the CMIP6 range, against 0.38$^\circ$C in the ocean reanalysis (Fig. \ref{fig:teleconnections}c). After El Niño, the TNA warms about as much as in GFDL-CM4 and less than in the CMIP6 mean and the reanalysis (Fig. \ref{fig:tna}a). In the emulator, this warming persists from FMA to JJA(+1), whereas in GFDL-CM4 it peaks in MAM(+1) and then decays. In the reanalysis, the warming is much stronger and also peaks in boreal spring. After La Niña, the cooling of the emulator is the weakest (Fig. \ref{fig:tna}b). Per degree of Niño-3.4 warming, however, the TNA response of the emulator is similar to that of GFDL-CM4 and the CMIP6 mean, and within the range of the reanalysis (Fig. \ref{fig:tna}c). In both SamudrACE and GFDL-CM4, the MAM TNA warming tends to grow with El Niño strength (Fig. \ref{fig:tna}d). The TNA cooling in the spring after La Niña depends much less on event strength, as in the CMIP6 ensemble, consistent with the plateau that \citet{casselman2023teleconnection} found for extreme La Niña in CESM1-WACCM. In the emulator, no La Niña reaches the very strong range (DJF(0) RONI below $-2^\circ$C), consistent with the positive skewness of its Niño-3.4 index. The few very strong La Niña events of GFDL-CM4 are followed by a stronger cooling, of about 0.45$^\circ$C.

The divergence in the upper troposphere shows the same westward displacement as the DJF rainfall. Above the equatorial Pacific, the divergence associated with El Niño is concentrated west of the date line in both models, most strongly in the emulator, whereas in the reanalysis it extends east of the date line (Figs. S8a-c). The emulator also produces a narrow dipole of divergence along the Andes that is absent in GFDL-CM4 and the reanalysis (Figs. S8a,e). The divergence pattern of the emulator correlates with the reanalysis at 0.58, below GFDL-CM4 (0.66) and the CMIP6 mean (0.80), although its zonal and meridional components correlate better, at about 0.7 (Figs. S8e-l). Over the central North Pacific (box in Figs. S8i-l), where the upper level divergence forced by tropical heating acts as a source of the Rossby waves that reach North America \citep{sardeshmukh_1988, jimenez2019nonlinearity}, the meridional component $\partial v/\partial y$ increases with Niño-3.4 at the same rate in the two models, close to the CMIP6 mean and weaker than in the reanalysis (Fig. S8n). It is also less tightly tied to ENSO, with correlations near 0.4 in both models, against 0.81 in the reanalysis (Fig. S8m). The zonal component $\partial u/\partial x$ in the same box decreases with Niño-3.4 at the same rate in the two models, more weakly than in the reanalysis (Fig. S8n).

\section{Conclusions and Discussion}\label{sec:discussion}

This study evaluated ENSO in control simulations of SamudrACE with diagnostics of the processes that generate it alongside those of its statistics and teleconnections. The main results are as follows.
\begin{itemize}
  \item The tropical Pacific mean state of the emulator has a cold tongue bias, and on multidecadal time scales ENSO variability is weaker when the zonal SST gradient is stronger.
  \item ENSO is weak and regular, with variability concentrated near 3 years and little at periods longer than 4 years.
  \item ENSO is locked to the seasonal cycle less strongly than in the reanalysis, whereas the decrease in the autocorrelation of Niño-3.4 anomalies across boreal spring is comparable.
  \item The emulator produces EP, CP, and coastal El Niño events, but very strong events are almost absent and ENSO nonlinearity is weak.
  \item The recharge oscillator has a growth rate and a period close to those of the reanalysis, and the weak ENSO is consistent with weak stochastic forcing.
  \item The PNA wave train of the boreal winter response to ENSO and the leading extratropical modes of Z500 variability are present, with the tropical rainfall response displaced westward and a weak TNA warming after El Niño.
\end{itemize}

In most of these properties, the emulator follows GFDL-CM4. The feedbacks differ mainly in the heat flux damping and in the response of sea surface height to the wind, and the heat budget of the emulator has a weaker zonal advective feedback, but the emulator is no more damped than GFDL-CM4 and has the same recharge oscillator period. The main departure from GFDL-CM4 lies instead in the stochastic forcing. The SST noise of the emulator is weaker, consistent with its lower ENSO amplitude. Its ACE2 component is trained with a mean squared error loss, which smooths the atmospheric variability and leads the emulator to underestimate precipitation extremes \citep{duncan_2026}. Coupled emulators with a deterministic atmosphere can also lose part of the ENSO power spectrum \citep{wu_2026}. The asymmetry between El Niño and La Niña is one of the few properties in which the emulator departs from GFDL-CM4 toward the reanalysis.

Beyond its weaker noise, the emulator lacks variability at periods longer than 4 years, which confines ENSO to a regular oscillation near 3 years with few strong events. El Niño recurs at intervals of 3 years, as expected when ENSO locks to a subharmonic of the annual cycle \citep{jin_1994,tziperman_1994}, and the weak noise of the emulator may allow this locking to persist. \citet{duncan_2026} found the same deficit in the interdecadal Pacific oscillation of the emulator. Very strong El Niño events, which in the reanalysis bring deep convection into the eastern equatorial Pacific \citep{cai_2014,takahashi_2016}, are almost absent, and the warm anomalies of the emulator are weaker in the eastern Pacific. During El Niño, its rainfall and upper level divergence stay west of the date line, and its extratropical teleconnections are displaced westward with them. The smoothing of the atmospheric variability may also contribute to the lack of strong events. Per degree of Niño-3.4 warming, the TNA responds as in GFDL-CM4, so its weak variability in the emulator reflects in part the weaker ENSO.

The regular ENSO of SamudrACE also shapes its predictability. As in GFDL-CM4, its Niño-3.4 anomalies lose their persistence in June and July, about a month later than in the reanalysis, and their autocorrelation drops about twice as much as in its training model. This lower predictability is consistent with \citet{karamperidou_2014}, who found that ENSO events are less predictable in inactive and more regular periods, in agreement with the higher forecast skill reported for models with stronger ENSO variability \citep{kirtman_1998,riveratello_2023a}. Beyond the barrier, the correlation of anomalies starting in boreal winter and spring turns negative at lags of 6-12 months, a memory of the coming phase change that a regular oscillation provides but that is much weaker in the reanalysis. Coupled emulators already produce seasonal forecasts \citep{wang_2024}, and a forecast system built on SamudrACE could therefore predict the transitions between El Niño and La Niña with more confidence than the real system allows. The growth of anomalies across boreal spring and the noise that interrupts the oscillation set the limits of ENSO predictability \citep{webster_1992,torrence_1998b}, and they are where the emulator departs most from its training model.

The emulator nonetheless retains the relationship between ENSO amplitude and the zonal SST gradient found in its training model. SamudrACE is trained to predict the states of GFDL-CM4 6 hours ahead in the atmosphere and 5 days ahead in the ocean, with a loss accumulated over trajectories of only 20 days \citep{duncan_2026}, a design inherited from machine learning weather prediction \citep{bi_2023,lam_2023,watt-meyer_2023}. The relationships set by fast coupled processes, such as the feedbacks and the seasonal locking of ENSO that they produce, are largely reproduced. This relationship instead emerges over decades, and its presence in SamudrACE indicates that the learned dynamics carry the interaction between ENSO and the mean state beyond the time scales seen in training. It appears despite the weak low-frequency variability of the emulator and together with an asymmetry between El Niño and La Niña close to that of the reanalysis, consistent with the rectification of the mean state by asymmetric ENSO events, one of the proposed mechanisms \citep{wyman_2020}. The strong events are another matter, as the 155 years of GFDL-CM4 output used for training \citep{duncan_2026} hold only a few of them. Because the emulator is fast and its components can be changed separately, it offers a way to trace where information from GFDL-CM4 is lost in training, for example by perturbing the mean state or the stochastic forcing and following the response of ENSO, and to test which mechanism carries this relationship in GFDL-CM4. Its response to such perturbations has not been evaluated here.

Our evaluation is limited to the preindustrial control climate on which the emulator was trained. Using a coupled emulator outside that climate raises a separate problem. SamudrACE is forced only by the preindustrial annual cycle of incoming solar radiation and is not expected to respond realistically to changes in CO$_2$ \citep{duncan_2026}. Atmospheric emulators that take CO$_2$ as an input show the same difficulty. Their responses to separate changes in SST and CO$_2$ are not entirely realistic \citep{watt-meyer_2025}, and they adjust too quickly to a new CO$_2$ concentration when coupled to a slab ocean \citep{clark_2025}. They also likely underestimate the radiative response to historical warming \citep{vanloon_2025} and depart most from their training model possibly where the training data hold few of the imposed SST patterns \citep{wu_2025}. Even with fixed forcing, the zonal SST gradient of SamudrACE tends to drift slowly over 500 years, whereas that of GFDL-CM4 does not. How the emulator would respond to other types of external forcing is also unknown, for example the precessional forcing of past climates such as the mid-Holocene, under which EP events weaken while CP events do not \citep{karamperidou_2015}. Because the relationship between ENSO amplitude and the mean state changes sign even under constant forcing \citep{wyman_2020}, reproducing it in a control run is a necessary first step, but it does not show that the emulator would capture how ENSO responds when the mean state itself is forced to change.

Coupled emulators can now generate centuries of ENSO simulations at a small fraction of the cost of the models they emulate, making it possible to evaluate their behavior with process-based diagnostics \citep{hua_2026} and to guide their development toward prediction. Our results highlight the importance of such evaluation: statistical agreement does not always imply that the underlying processes are represented faithfully. SamudrACE’s recharge oscillator has the same period as that of its training dynamical model (GFDL-CM4), yet El Niño recurs every three years; its Niño-3.4 index is skewed as in the reanalysis, while its E index is only weakly skewed. Although the emulator captures the feedbacks and recharge dynamics, gaps remain in stochastic forcing, variability at periods longer than four years, and strong events. Therefore, SamudrACE should be used with caution in studies that depend on these features, including studies of extreme events, decadal ENSO modulation, or predictability. Stochastic training of the atmosphere is planned for future versions \citep{duncan_2026} and has been applied to a coupled emulator of E3SMv3 \citep{wu_2026}; the diagnostics used here can test whether it addresses these gaps. Our conclusions are based on five control runs from a single checkpoint, so larger ensembles and emulators trained under different settings are needed to assess how robust the gaps are. Because these simulations are inexpensive, the centuries of data needed to sample ENSO diversity and its decadal changes are within reach for each new emulator version. More broadly, coupled emulators require the same process-based evaluation as GCMs, including assessment of their feedbacks, recharge dynamics, and heat budgets, in order to build confidence in their use for Earth system research and process-isolating experiments such as the Pacific pacemaker experiments of \citet{hua_2026}.

\clearpage
\section*{Acknowledgments}
This work was supported by U.S. National Science Foundation Awards \#2334306 and \#2202663. GRT was also supported by U.S. National Science Foundation Award \#2149133. The analysis used computing resources provided by the Casper system (\url{https://ncar.pub/casper}) at NCAR's Computational and Information Systems Laboratory, sponsored by the National Science Foundation. The technical support and advanced computing resources from University of Hawai’i Information Technology Services -- Research Cyberinfrastructure, funded in part by National Science Foundation CC* Awards \#2201428 and \#2232862, are gratefully acknowledged. This is SOEST contribution no. XXXXX.

\section*{Data Availability Statement}
The CMIP6 piControl simulations are available from the Earth System Grid Federation. ORAS5 and ERA5 are available from the Copernicus Climate Change Service Climate Data Store (\url{https://cds.climate.copernicus.eu}). The CPC teleconnection indices are available at \url{https://www.cpc.ncep.noaa.gov/data/teledoc/telecontents.shtml}. The recharge oscillator was fitted with the XRO package \citep{zhao_2024a}. The SamudrACE-CM4-piControl checkpoint is available from Hugging Face (\url{https://huggingface.co/allenai/SamudrACE-CM4-piControl}). The code and derived data used to produce the figures are available on Zenodo \citep{riveratello_2026a}.

\clearpage
\section*{Supplemental Material}
\setcounter{figure}{0}
\setcounter{table}{0}
\renewcommand{\thefigure}{S\arabic{figure}}
\renewcommand{\thetable}{S\arabic{table}}
\renewcommand{\theHfigure}{S\arabic{figure}}
\renewcommand{\theHtable}{S\arabic{table}}

\begin{longtable}{lll}
\caption{CMIP6 models and piControl members used in this study. Variables: \texttt{ts}, \texttt{pr}, \texttt{zg}, \texttt{ua}, \texttt{va}, \texttt{tauu}, \texttt{rsds}, \texttt{rsus}, \texttt{rlds}, \texttt{rlus}, \texttt{hfls}, \texttt{hfss} (Amon); \texttt{thetao}, \texttt{uo}, \texttt{vo}, \texttt{zos} (Omon).}\label{tab:cmip6_models}\\
\toprule
Model & Institution & Member \\
\midrule
\endfirsthead
\toprule
Model & Institution & Member \\
\midrule
\endhead
\bottomrule
\endfoot
ACCESS-CM2 & CSIRO-ARCCSS & r1i1p1f1 \\
BCC-CSM2-MR & BCC & r1i1p1f1 \\
CAMS-CSM1-0 & CAMS & r1i1p1f1 \\
CAS-ESM2-0 & CAS & r1i1p1f1 \\
CESM2 & NCAR & r1i1p1f1 \\
CESM2-FV2 & NCAR & r1i1p1f1 \\
CESM2-WACCM & NCAR & r1i1p1f1 \\
CESM2-WACCM-FV2 & NCAR & r1i1p1f1 \\
CMCC-CM2-SR5 & CMCC & r1i1p1f1 \\
CMCC-ESM2 & CMCC & r1i1p1f1 \\
CNRM-CM6-1 & CNRM-CERFACS & r1i1p1f2 \\
CNRM-CM6-1-HR & CNRM-CERFACS & r1i1p1f2 \\
CNRM-ESM2-1 & CNRM-CERFACS & r1i1p1f2 \\
CanESM5 & CCCma & r1i1p1f1 \\
E3SM-2-0 & E3SM-Project & r1i1p1f1 \\
E3SM-2-0-NARRM & E3SM-Project & r1i1p1f1 \\
E3SM-2-1 & E3SM-Project & r1i1p1f1 \\
EC-Earth3-AerChem & EC-Earth-Consortium & r1i1p1f1 \\
EC-Earth3-CC & EC-Earth-Consortium & r1i1p1f1 \\
EC-Earth3-LR & EC-Earth-Consortium & r1i1p1f1 \\
EC-Earth3-Veg-LR & EC-Earth-Consortium & r1i1p1f1 \\
FGOALS-f3-L & CAS & r1i1p1f1 \\
GISS-E2-1-G & NASA-GISS & r1i1p1f1 \\
GISS-E2-2-H & NASA-GISS & r1i1p1f1 \\
GISS-E3-G & NASA-GISS & r1i1p103f1 \\
HadGEM3-GC31-LL & MOHC & r1i1p1f1 \\
HadGEM3-GC31-MM & MOHC & r1i1p1f1 \\
INM-CM4-8 & INM & r1i1p1f1 \\
INM-CM5-0 & INM & r1i1p1f1 \\
IPSL-CM6A-MR1 & IPSL & r1i1p1f1 \\
MIROC-ES2L & MIROC & r1i1p1f2 \\
MIROC6 & MIROC & r1i1p1f1 \\
MPI-ESM-1-2-HAM & HAMMOZ-Consortium & r1i1p1f1 \\
MPI-ESM1-2-HR & MPI-M & r1i1p1f1 \\
MPI-ESM1-2-LR & MPI-M & r1i1p1f1 \\
MRI-ESM2-0 & MRI & r1i1p1f1 \\
UKESM1-0-LL & MOHC & r1i1p1f2 \\
\end{longtable}

\clearpage

\begin{figure}[p]
  \centering
  \includegraphics[width=\textwidth]{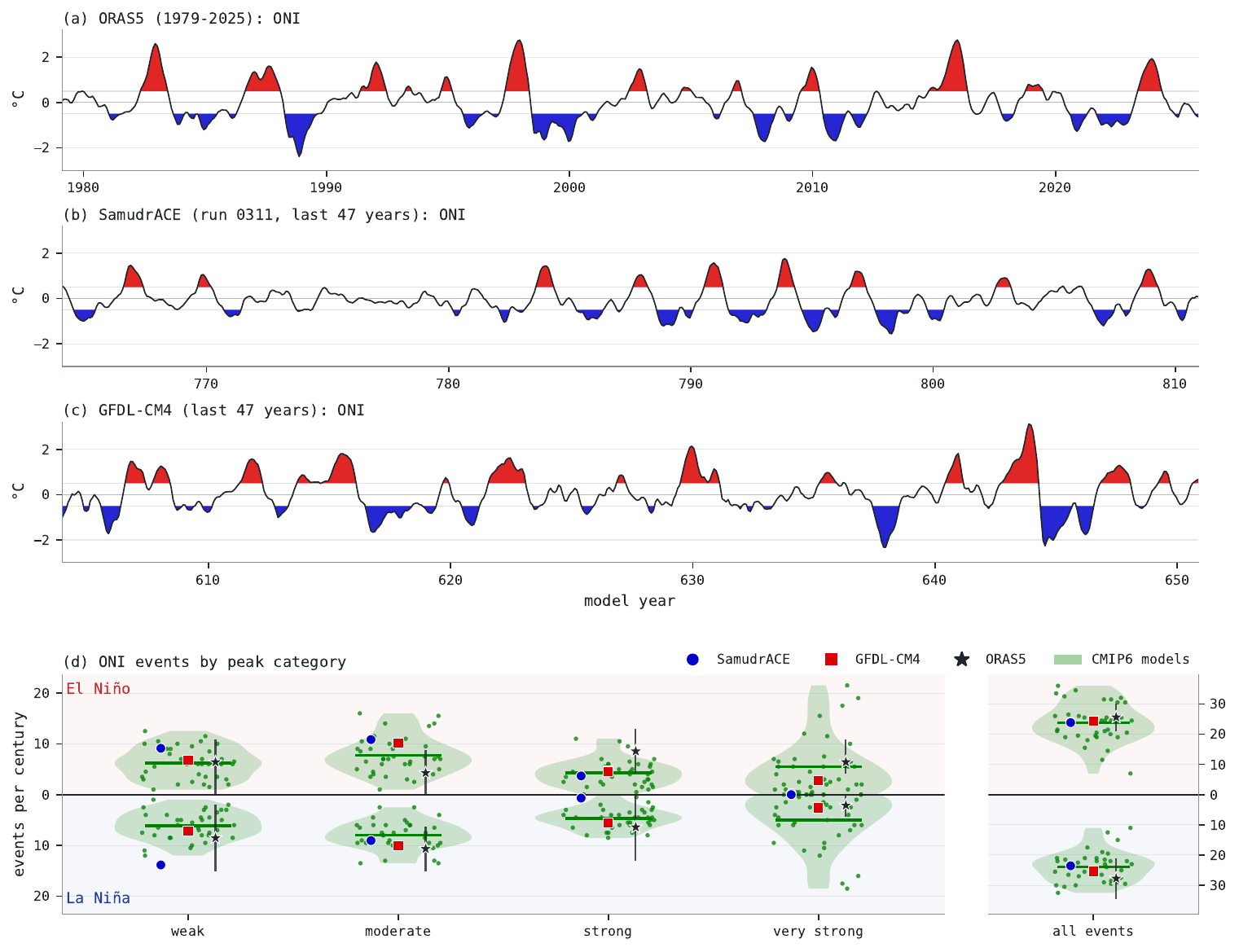}
  \caption{As in Fig. 5, but for ONI.}
\end{figure}

\begin{figure}[p]
  \centering
  \includegraphics[width=\textwidth]{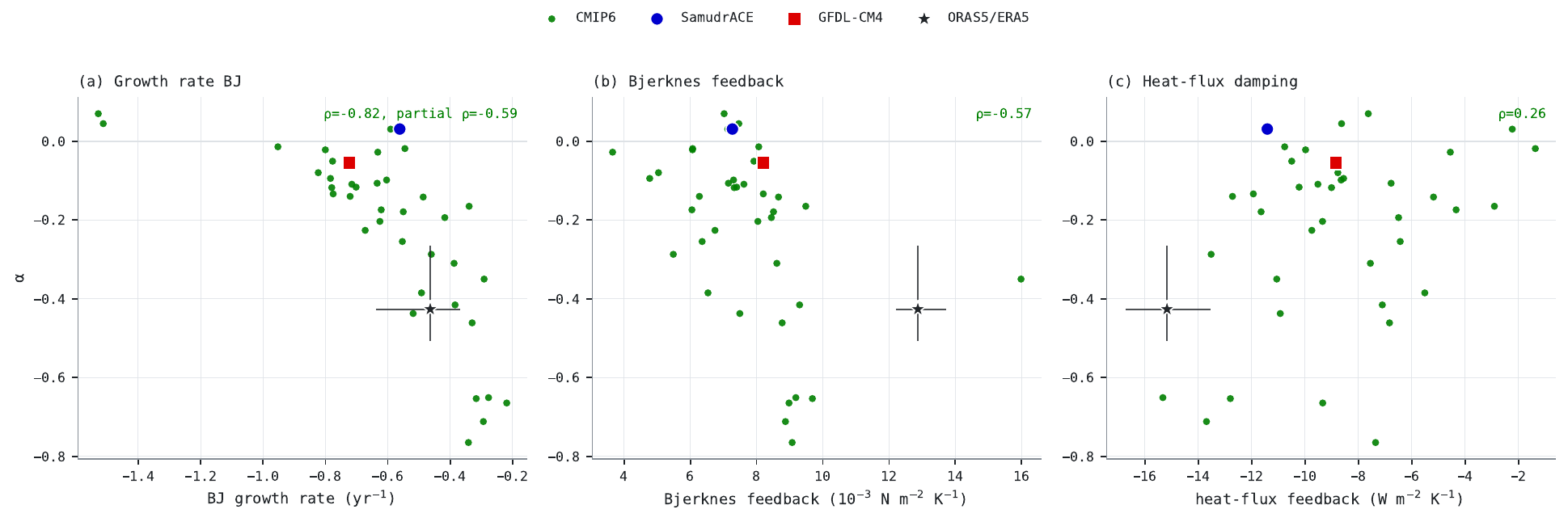}
  \caption{$\alpha$ against (a) the recharge oscillator growth rate $\mathrm{BJ}$ (yr$^{-1}$), (b) the Bjerknes feedback (10$^{-3}$ N m$^{-2}$ $^\circ$C$^{-1}$), and (c) the heat flux feedback (W m$^{-2}$ $^\circ$C$^{-1}$) for the CMIP6 models (points), SamudrACE (mean of the control runs), GFDL-CM4, and the reanalysis. Each panel gives the rank correlation across the 37 models ($\rho$); (a) also gives the partial rank correlation with the dependence on Niño-3.4 amplitude removed. Black lines show the 5\%-95\% bootstrap range of the reanalysis.}
\end{figure}

\begin{figure}[p]
  \centering
  \includegraphics[width=\textwidth]{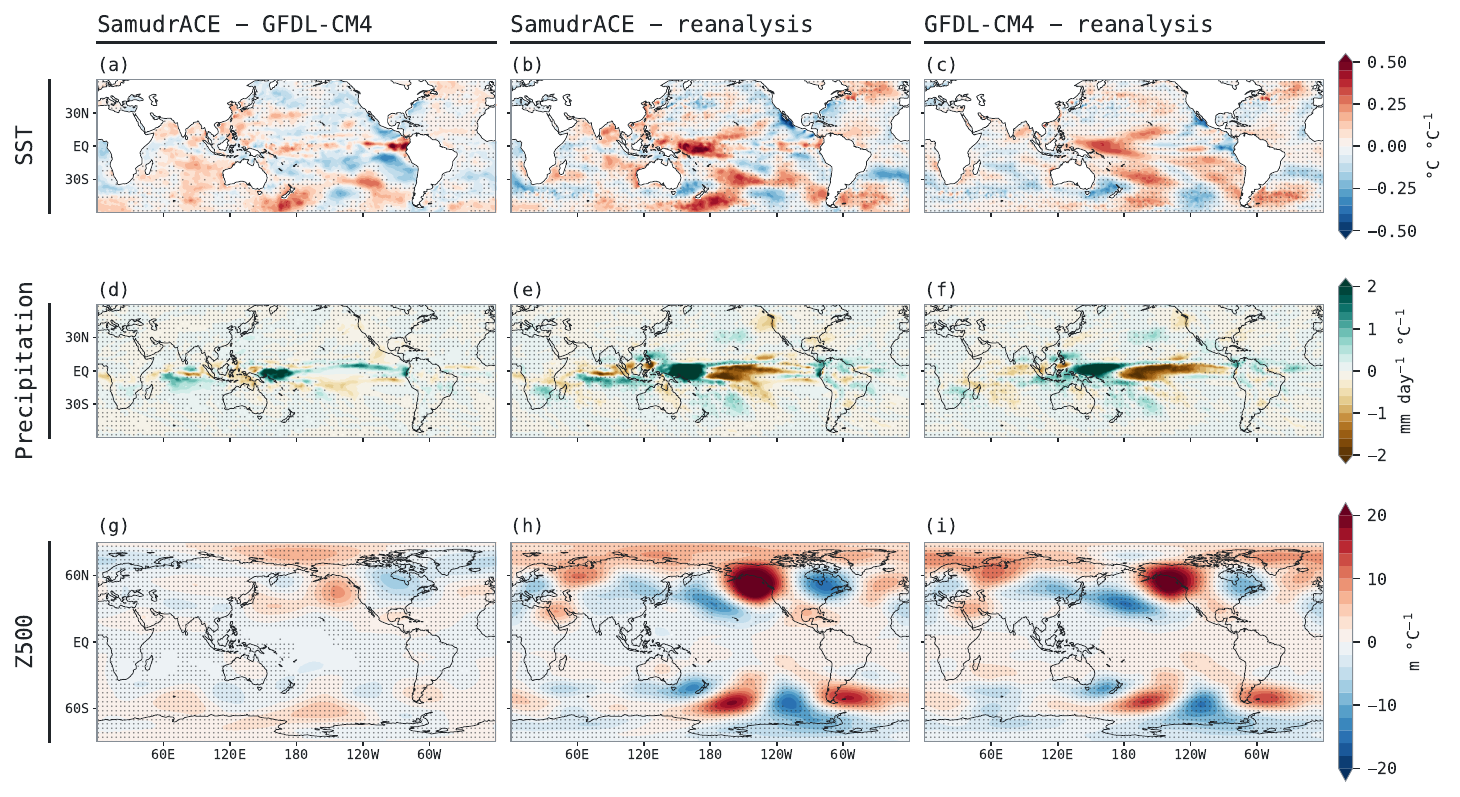}
  \caption{Differences between the DJF regression maps of Fig. 12 for (a-c) SST ($^\circ$C\,$^\circ$C$^{-1}$), (d-f) precipitation (mm day$^{-1}$\,$^\circ$C$^{-1}$), and (g-i) Z500 (m\,$^\circ$C$^{-1}$). Columns show SamudrACE minus GFDL-CM4, SamudrACE minus the reanalysis, and GFDL-CM4 minus the reanalysis. Stippling marks grid points where the two regressions do not differ significantly (two-sided $t$ test with the false discovery rate controlled at 0.10).}
  \label{fig:s_diff_djf}
\end{figure}

\begin{figure}[p]
  \centering
  \includegraphics[width=\textwidth]{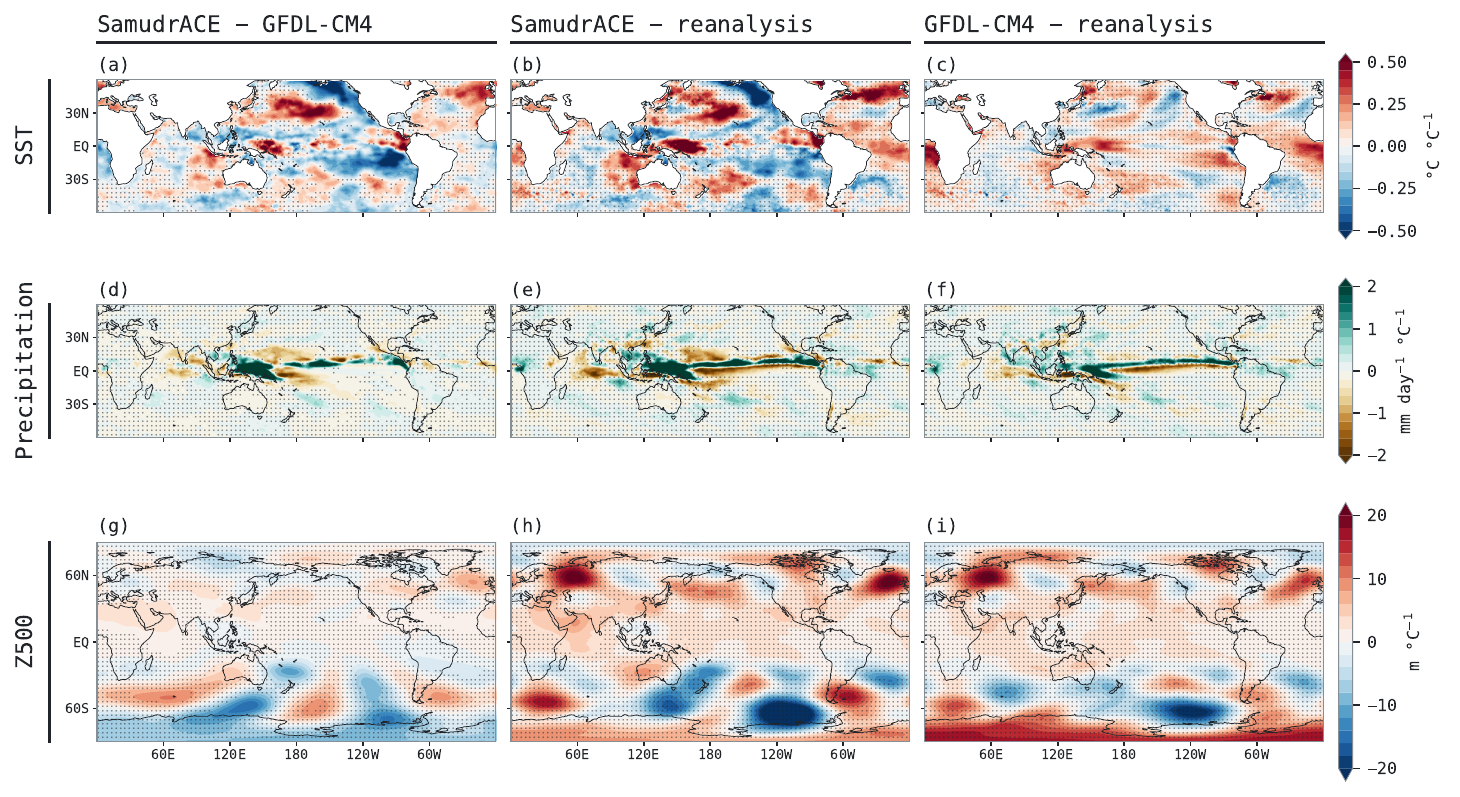}
  \caption{As in Fig. \ref{fig:s_diff_djf}, but for the JJA regression maps of Fig. 14.}
  \label{fig:s_diff_jja}
\end{figure}

\begin{figure}[p]
  \centering
  \includegraphics[width=\textwidth]{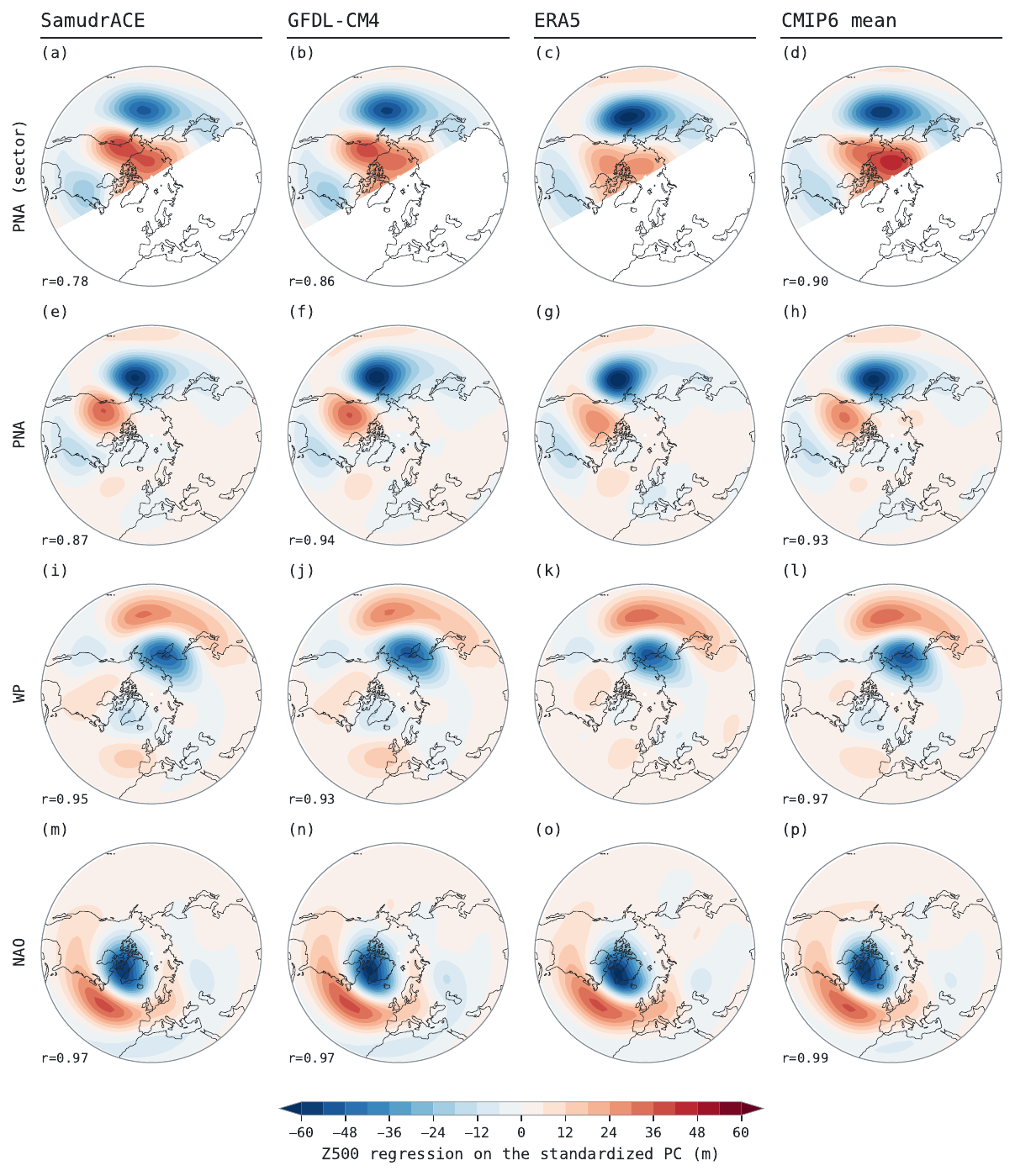}
  \caption{Regression of monthly Z500 anomalies on the standardized principal component (m per standard deviation) of (a-d) the PNA sector EOF and of the (e-h) PNA, (i-l) WP, and (m-p) NAO rotated EOFs, for SamudrACE (mean of the control runs), GFDL-CM4, ERA5 (1979-2025), and the mean of the 37 CMIP6 models. Numbers give the pattern correlation with ERA5. The remaining rotated EOFs are shown in Fig. \ref{fig:s_modes_nh}.}
  \label{fig:modes_nh}
\end{figure}

\begin{figure}[p]
  \centering
  \includegraphics[width=\textwidth]{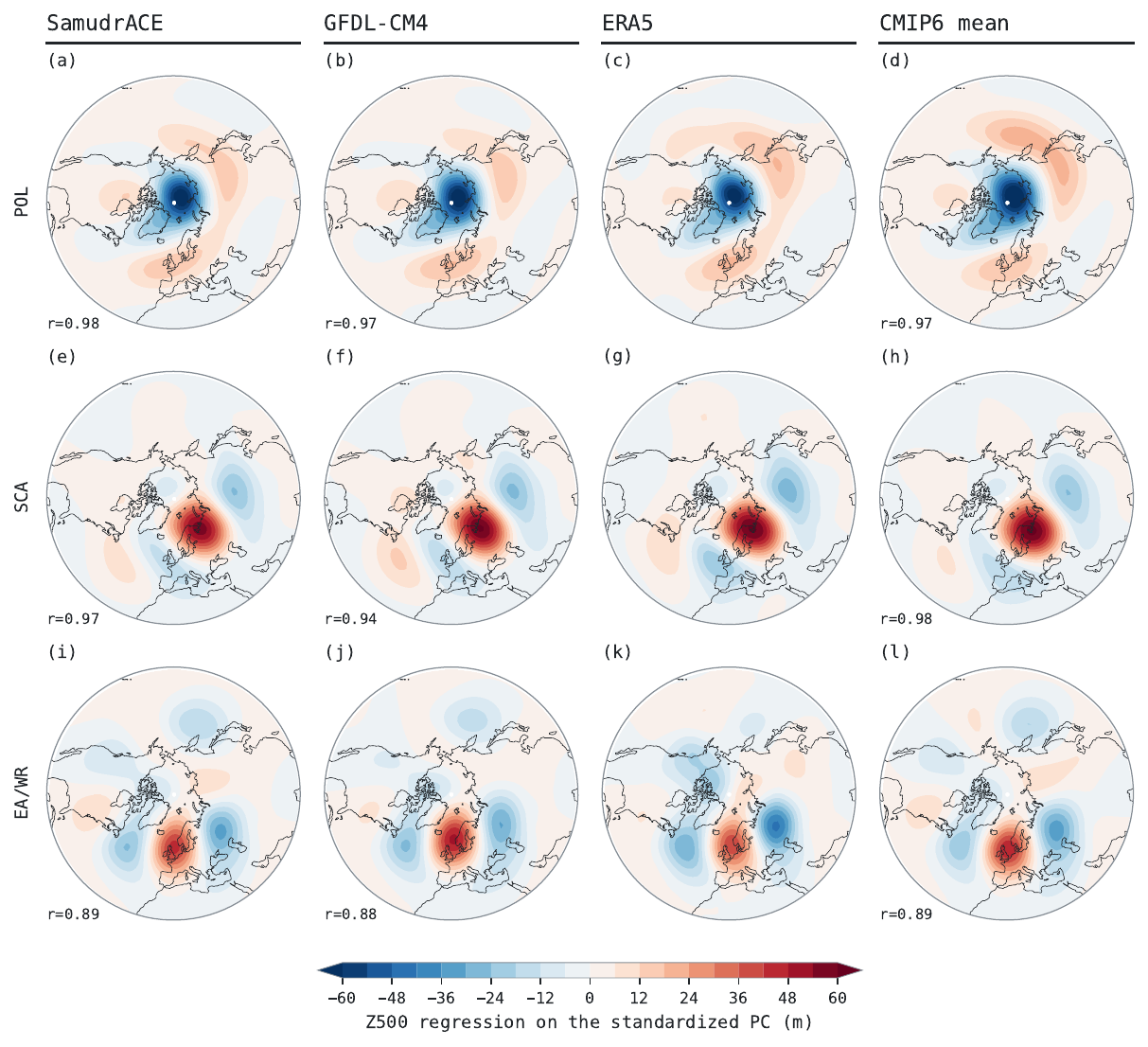}
  \caption{As in Fig. \ref{fig:modes_nh}, but for the (a-d) Polar/Eurasia (POL), (e-h) Scandinavia (SCA), and (i-l) East Atlantic/Western Russia (EA/WR) rotated EOFs.}
  \label{fig:s_modes_nh}
\end{figure}

\begin{figure}[p]
  \centering
  \includegraphics[width=\textwidth]{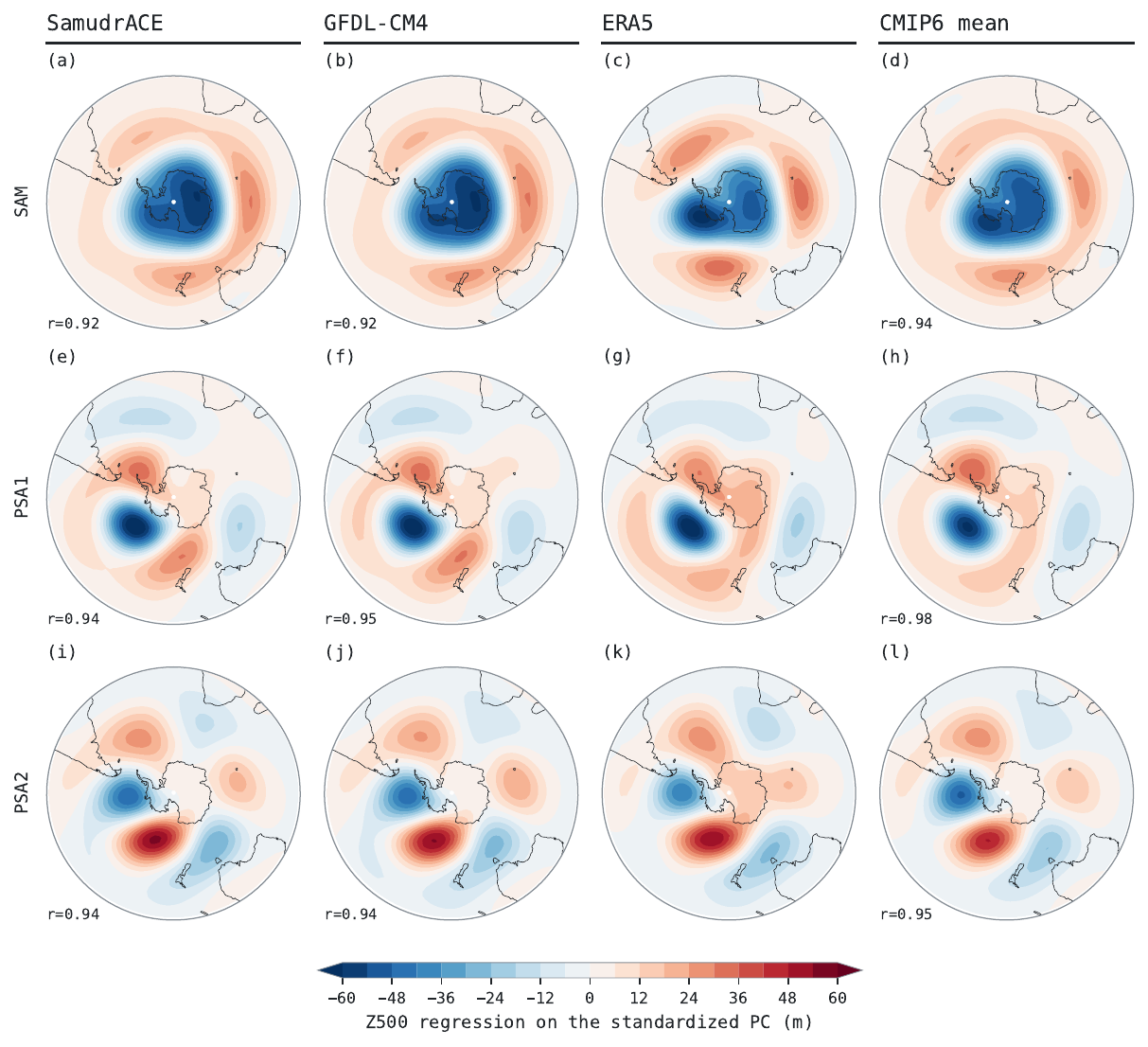}
  \caption{As in Fig. \ref{fig:modes_nh}, but for the Southern Hemisphere EOFs: (a-d) SAM, (e-h) PSA1, and (i-l) PSA2. PSA1 and PSA2 are rotated to best match those of ERA5.}
\end{figure}

\begin{figure}[p]
  \centering
  \includegraphics[width=\textwidth]{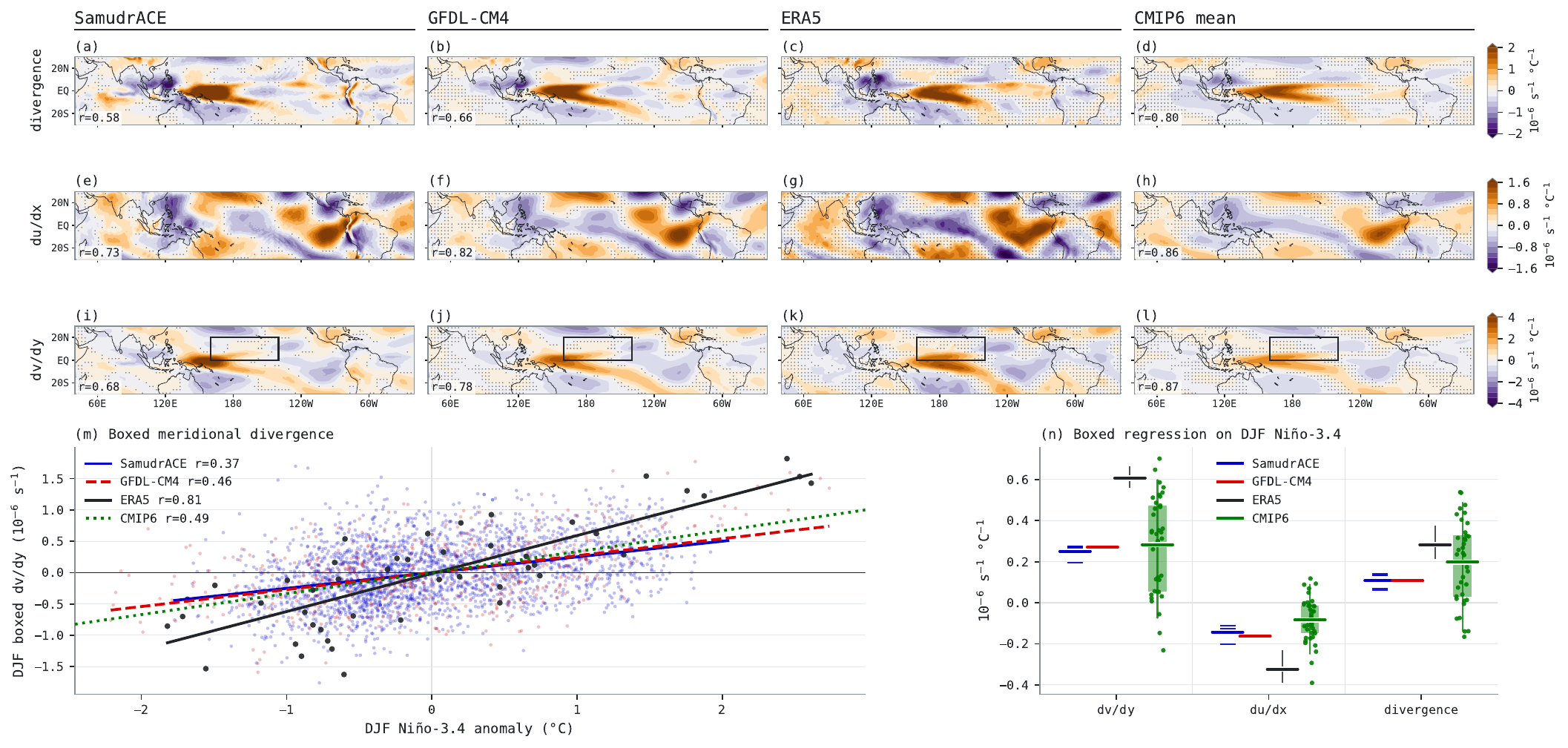}
  \caption{Regression of DJF (a-d) divergence, (e-h) its zonal component $\partial u/\partial x$, and (i-l) its meridional component $\partial v/\partial y$ in the 125-247 hPa layer (10$^{-6}$ s$^{-1}$\,$^\circ$C$^{-1}$) on the DJF Niño-3.4 anomaly for SamudrACE (mean of the control runs), GFDL-CM4, ERA5 (1979-2025), and the mean of the 37 CMIP6 models. Numbers give the pattern correlation with ERA5 over 30$^\circ$S-30$^\circ$N. Stippling is as in Fig. 12. (m) DJF $\partial v/\partial y$ averaged over the box in (i-l) (0-20$^\circ$N, 160$^\circ$E-140$^\circ$W) against the DJF Niño-3.4 anomaly, with least squares fits and their correlation $r$. The GFDL-CM4 line is dashed; the dotted line shows the CMIP6 median slope and correlation. (n) Regression coefficients of the boxed $\partial v/\partial y$, $\partial u/\partial x$, and divergence on DJF Niño-3.4. Horizontal bars mark values over the full record and thin ticks each SamudrACE run. CMIP6 points show individual models, with boxes and whiskers for their interquartile and 5\%-95\% ranges. Black lines show the 5\%-95\% bootstrap range of the reanalysis.}
\end{figure}

\end{document}